\documentclass[journal]{IEEEtran} % double column

\usepackage{color}
\usepackage{balance}
\usepackage{graphicx}
\usepackage{enumerate}
\usepackage{subfigure}
\usepackage{algorithm}
\usepackage{algorithmic}
\usepackage{booktabs}
\usepackage{cite}
\usepackage{amssymb}
\usepackage{amsmath}
\usepackage{flushend}
\usepackage[table]{xcolor}
\usepackage{array}
\usepackage{booktabs}
\usepackage[table]{xcolor}
\usepackage{array}
\usepackage{booktabs}
\usepackage[table]{xcolor}
\usepackage{array}
\usepackage{booktabs}
\usepackage{makecell}

\begin{document}

\title{A Survey on Optical Wireless Integrated Sensing and Communication}
	
\author{Chen Chen, \IEEEmembership{Senior Member, IEEE}, Yungui Nie, Tiantian Chu, Zuzheng Wang, Zhihong Zeng, Dengke Wang, Fengli Yang, Jia Ye, and Harald Haas, \IEEEmembership{Fellow, IEEE}

\thanks{This work was supported in part by the National Natural Science Foundation of China under Grant 62271091 and Grant 62501088; in part by the Natural Science Foundation of Chongqing under Grant CSTB2026NSCQ-GPX1079; and in part by the Open Research Fund of National Mobile Communications Research Laboratory, Southeast University under Grant 2026D08. \textit{(Corresponding authors: Chen Chen; Yungui Nie.)}}

\thanks{Chen Chen, Zuzheng Wang, Zhihong Zeng, Dengke Wang, and Fengli Yang are with the School of Microelectronics and Communication Engineering, Chongqing University, Chongqing 400044, China (e-mail: c.chen@cqu.edu.cn; 202612101762@stu.cqu.edu.cn; zhihong.zeng@cqu.edu.cn; dengke.wang@cqu.edu.cn; cqu\_yfl@cqu.edu.cn).}

\thanks{Yungui Nie is with the School of Electronic and Information Engineering, Soochow University, Suzhou, Jiangsu 215006, China (e-mail: 20234028002@stu.suda.edu.cn).}

\thanks{Tiantian Chu and Jia Ye are with the State Key Laboratory of Power Transmission Equipment Technology, School of Electrical Engineering, Chongqing University, Chongqing 400044, China (e-mail: 20241101050@stu.cqu.edu.cn; jia.ye@cqu.edu.cn).}

\thanks{Harald Haas is with the Department of Engineering, Electrical Engineering Division, Cambridge University, CB3 0FA Cambridge, UK (e-mail: huh21@cam.ac.uk).}
}

\markboth{}
{}

\maketitle

\begin{abstract}
The growing demand for high-speed wireless connectivity and accurate sensing has motivated the integration of communication and sensing in optical wireless systems. Optical wireless integrated sensing and communication (OW-ISAC) combines information transmission with spatial and environmental sensing through shared optical signals, transceiver hardware and transmission resources. This survey provides a comprehensive review of OW-ISAC systems, covering their architectures, key technologies and emerging future directions. We first introduce the general system architecture and distinguish directive and reflective OW-ISAC systems according to the optical propagation paths used to obtain sensing information. For both systems, we systematically examine channel modeling, waveform design, and sensing algorithms, highlighting how propagation characteristics, device constraints, and receiver configurations shape communication-sensing performance tradeoffs. We then review communication-sensing multiplexing in directive systems, bidirectional transmission in reflective systems, and multiple-access schemes for both architectures, clarifying their resource-sharing mechanisms and signal separation requirements. The review further covers cooperative OW-ISAC, reconfigurable intelligent surface (RIS)-aided OW-ISAC, and power transfer OW-ISAC systems, emphasizing information exchange, optical path control, and the coordination of communication, sensing and energy harvesting. Finally, we  discuss challenges and future directions concerning mobility, networking, underwater and air–water scenarios, intelligence and security, providing guidance for the design and evaluation of reliable OW-ISAC systems.
\end{abstract}
 

\section{Introduction}

Mobile networks are beginning to acquire and use information about terminals and their surroundings while providing data connectivity. As applications such as the Internet of Things (IoT), immersive interaction, smart manufacturing and smart healthcare continue to develop, wireless networks need to better balance transmission capacity, connection density, reliability and energy efficiency. Building on the ongoing evolution of 5G networks, research toward 6G places greater emphasis on security and resilience, ubiquitous intelligence and sustainability, while identifying integrated sensing and communication (ISAC) as a key usage scenario for future networks \cite{Liu2022Integrated, chi2020visible, Walid2019a}. Indoor robots need position or orientation estimates while receiving task commands. Mobile optical terminals must maintain link alignment during transmission and cooperating devices need to exchange measurements of their operating states. The International Telecommunication Union identifies ISAC as an IMT-2030 usage scenario, providing a framework for wireless networks to support both functions \cite{IMT2030ITU}. These requirements are driving wireless networks toward coordinated operation across multiple technologies and the integration of diverse service functions. 

\subsection{OWC}

Existing wireless communication systems primarily rely on radio-frequency (RF) signals to convey information \cite{Lu2015Wireless, Adesina2022Adversarial}. As traffic volumes and the number of connected devices increase, some RF bands face limited spectrum availability and increasingly complex interference coordination. Therefore, expanding the usable spectrum has become an important research direction for increasing network capacity. Optical wireless communication (OWC) offers abundant spectrum resources and the potential for high-speed transmission, providing a complementary approach to RF communication for increasing wireless network capacity \cite{mesleh2011on, Al2018Optical, Chowdhury2019a,he2025advanced}. OWC spans the visible \cite{Komine2004Fundamental}, infrared \cite{Kahn1997Wireless} and ultraviolet \cite{Robert2011UV} bands, with optical sources, link configurations and receiver architectures tailored to different application requirements. Early indoor infrared studies demonstrated data transmission through diffuse reflections from walls and ceilings and developed impulse-response models for indoor optical multipath propagation \cite{Kahn1997Wireless, Barry1993Simulation}. Advances in optoelectronic devices and solid-state lighting have provided a practical foundation for OWC. Light-emitting diodes (LEDs) \cite{Tsonev2014a} and laser diodes (LDs) \cite{Bilal2015Going} can serve as optical sources for different types of wireless transmitters. In visible-light systems, rapid LED intensity modulation allows illumination and data transmission to share light sources and parts of the infrastructure, supporting indoor wireless access, IoT connectivity and positioning \cite{Pathak2015Visible}. OWC networks with multiple access points and mobility management can cooperate with RF networks such as Wi-Fi \cite{Haas2016What}. OWC also supports outdoor interconnection and backhaul \cite{Khalighi2014Survey} and high-speed underwater links subject to absorption and scattering \cite{Zeng2017a}. However, abundant optical spectrum does not imply an equally broad modulation bandwidth in practical OWC links, whose performance still depends on device responses and specific propagation conditions. For example, LED-based links may be constrained by limited modulation bandwidth and device nonlinearity, requiring appropriate modulation \cite{nie202405, nie2025Interference}, equalization \cite{li2014high, chen2021digital}, and other signal processing techniques \cite{nie2025Multi} to improve transmission performance. Hence, further development of OWC requires coordinated device, signal processing and network design that accounts for propagation conditions and integrates communication, positioning and environmental sensing to support future network services.

In intensity modulation and direct detection (IM/DD), the transmitted optical power must be nonnegative and satisfy average-power constraints and the linear operating range of the devices. Orthogonal frequency-division multiplexing (OFDM) uses subcarrier allocation to accommodate frequency-selective channels \cite{nie202405}. Techniques such as direct-current biasing and asymmetric clipping produce waveforms that meet the optical transmission constraints \cite{Jiang2018Investigation, Bilal2014Hybrid}. High-speed visible light communication (VLC) prototypes illustrate the benefits of device improvements and parallel transmission. For example, a single gallium nitride micro-LED combined with OFDM can support Gbps-rate transmission \cite{Tsonev2014a}, while wavelength-division multiplexing (WDM) across LEDs emitting at different wavelengths can further increase the aggregate rate \cite{Chun2016LED}. LDs provide suitable sources for high-speed or directional links, whose implementation depends on transmitter and receiver responses, the link budget and optical safety constraints \cite{Bilal2015Going}. Therefore, assessments of optical link capacity should specify the available modulation bandwidth, transmission distance and reception conditions. Image sensors offer another receiver option, which can recover modulated data through rolling-shutter sampling and distinguish multiple light sources spatially \cite{Danakis2012Using}. These capabilities provide a hardware basis for acquiring data and spatial measurements with the same receiver front end.

At the network level, the directionality of optical signals supports localized coverage and spatial reuse, while receiver arrays can exploit differences in spatial channels to separate parallel data streams. Because optical links are sensitive to terminal orientation, blockage and the receiver field of view (FOV), indoor optical networks need to account for link adaptation, access point selection and handover and coordination with RF networks \cite{Soltani2019Modeling, Paramita2023a}. Integrating sensing into these networks also calls for consideration of compatibility with existing physical layers and access procedures. 

In addition, optical wireless link design varies with the propagation medium and coverage scale. Outdoor free-space optical (FSO) communication must account for atmospheric attenuation, turbulence and pointing errors, along with beam acquisition and tracking \cite{Dirk2008Fading}. Underwater OWC experiences power loss and temporal spreading due to absorption and scattering, with performance depending on water properties, wavelength and transmitter-receiver geometry \cite{Zeng2017a}. Scattering can also support non-line-of-sight (NLOS) ultraviolet links under certain conditions \cite{Robert2011UV}. These environments impose different optical power budgets, usable bandwidths and receiver architectures, which in turn determine which optical measurements are available for sensing. In OWC, the receiver typically estimates the resulting channel variations to maintain reliable transmission \cite{Pradhan2024Time}. When the transmitted signal is known and the transmitter and receiver are calibrated, the same variations can reveal spatial information \cite{Barry1993Simulation}. This relationship provides a physical basis for using optical communication links for sensing.

\subsection{OWS}

In this survey, optical wireless sensing (OWS) refers to methods that use unguided optical signals to estimate the state of a target, terminal, or scene. Typical tasks include positioning, ranging, velocity estimation, imaging and activity recognition. Optical receivers can measure the intensity, direction of arrival, arrival time, phase, or frequency of incoming signals, while cameras can capture the spatial distribution of light. OWS systems can use existing lighting or communication beacons and exploit changes caused by reflection or blockage. They can also transmit a known probing waveform and analyze the resulting echoes. The information that can be inferred depends on the physical relationship among the measured quantities, the propagation paths and the parameters of interest. For example, because changes in distance, transmit power, receiver orientation, or blockage can produce similar variations in received optical power, position estimation relies on geometric constraints, calibration information, or other independent observations \cite{Huang2020Design, Almadani2021Experimental}.

Visible light positioning (VLP) is a representative form of sensing based on directly received light. Chen et al. used an attention-based BiLSTM-CNN to estimate indoor receiver positions from LED signal strengths~\cite{chen2026abcivlp}. Receivers based on photodetectors (PDs) can use the received power or other signal features of multiple beacons for positioning, while imaging receivers derive geometric constraints from the apparent directions of light sources in the image. Luminaires at known locations can serve as spatial anchors, allowing terminals to estimate their position and orientation from received signal strength (RSS) measurements \cite{Li2014Epsilon} or from the projections of the luminaires in an image \cite{Kuo2014Luxapose}. Other prototypes have explored the use of smartphones and existing luminaires \cite{Zhang2016LiTell}, as well as dedicated optical receivers \cite{Cincotta2018QADA}, illustrating the importance of source identification and calibration for positioning. Receiver FOV also affects positioning availability \cite{Huang2025LimitedFOV}. In addition, angle of arrival (AOA), time difference of arrival (TDOA) and phase difference of arrival (PDOA) provide geometric information beyond intensity measurements. AOA measurements establish constraints from the direction of incident light and are sensitive to lens characteristics, detector layout and orientation calibration \cite{Cincotta2018QADA}. TDOA exploits differences in propagation time across paths and relies on a timing reference at the transmitters or within the measurement chain \cite{Du2018Demonstration}. PDOA can infer path length differences from the phase differences between modulation components and requires accounting for phase ambiguities and hardware-induced offsets \cite{Zhang2019Robust}. Comparisons among these methods should consider the number and placement of anchors, receiver rotation and the ability to resolve multipath components.

Reflection-based sensing estimates target states from optical signals returned by target surfaces or dedicated reflectors. Time-of-flight (ToF) ranging uses the propagation delay of light as its observable. Pulsed systems can directly measure the interval between transmission and echo arrival, while coded probing can estimate the delay from the cross-correlation peak between the known waveform and the echo. When a target lies outside the direct LOS, the temporal structure of indirectly scattered light can also provide information for reconstructing its shape \cite{Velten2012Recovering}. Photon counting and time-resolved detection can support depth recovery at low light levels, with performance depending on background counts, receiver aperture, integration time and algorithmic assumptions \cite{Kirmani2014First, Li2021Single}. Corner cube reflectors (CCRs) can return incident light toward the source within a certain range of incidence angles, making them suitable for ranging applications where reflective markers can be deployed and the illumination and reception geometry is appropriate \cite{Murphy2013Polarization,chen2024retroreflective}. Coherent optical frequency-modulated continuous-wave (FMCW) sensing extracts time-delay or radial-velocity information from the beat frequency between the returned signal and a local optical reference. Range resolution depends on the effective frequency-sweep bandwidth, while target motion introduces an additional Doppler component, requiring appropriate sweep sequence design and calibration of chirp nonlinearity. Studies on coherent ranging using integrated photonic devices have explored beam steering, parallel ranging, and joint range and velocity estimation \cite{Poulton2017Coherent,Riemensberger2020Massively}.

Another branch of optical sensing estimates human activities or object motion from changes in blockage and reflection, with requirements for observation dimensions, temporal resolution and privacy that differ from those of geometric ranging. For example, ambient light variations can be used for gesture recognition \cite{Venkatnarayan2018Gesture}, while shadows cast by the human body under modulated illumination can enable pose reconstruction \cite{Li2015Human}, with the latter also demonstrating the potential of lighting infrastructure to support both communication and sensing. For OWS, different sensing tasks require different optical signal features and observables, providing guidance for preserving sensing capabilities when communication functions are subsequently integrated.

\subsection{OW-ISAC}

Communication and radar sensing systems have been designed for different objectives: communication systems focus on reliable information delivery, whereas radar systems extract target parameters, such as range, velocity and angle from received signals. Their separate deployment can result in duplicated hardware, competing resource requirements and limited information exchange. The potential to integrate communication and sensing motivates ISAC, which coordinates the two functions through resource sharing and joint design \cite{Pin2021Integrated}. ISAC addresses these issues by sharing hardware, spectrum, waveforms or processing resources according to the system architecture. Beyond resource sharing, sensing information can assist beam alignment, user tracking and resource allocation \cite{Liu2020RadarAssisted}, while communication networks can support the exchange and fusion of sensing data \cite{Shi2022DeviceFree}. Much of the existing ISAC research has focused on RF systems, covering communication-centric, sensing-centric and jointly designed approaches \cite{Shi2022DeviceFree, Liu2020RadarAssisted, Pegoraro2024RAPID, Bekar2021Joint, Liu2018OptimalWaveform}. These studies have established foundations for waveform design, receiver processing and communication–sensing performance tradeoffs. However, the capabilities of RF-ISAC remain constrained by available bandwidth, antenna aperture, interference and hardware limitations. These constraints have motivated the exploration of complementary technologies, while advances in optical communication and sensing devices have provided a foundation for integrating communication and sensing in optical systems \cite{Zhang2026Integrated}.

Optical ISAC (O-ISAC) applies the integration of communication and sensing to optical systems, using optical signals to support both information delivery and the acquisition of target or environmental information. Optical communication conveys data by modulating optical signals, whereas optical sensing extracts information from changes in these signals during propagation and interaction with targets. The two functions share common elements in light source, modulation, detection and signal processing, providing a foundation for hardware reuse and coordinated design. Depending on the architecture, communication and sensing can share light sources, modulators, detectors or selected processing units with their performance coordinated through waveform design \cite{du2025flexible}, power allocation \cite{Wen2024Power} and resource allocation \cite{wen2024free}. Integration can range from sharing selected hardware and resources to jointly designing signals and using sensing results to adapt communication, as demonstrated by position-assisted optical beamforming \cite{Li2025Adaptive}. O-ISAC encompasses different propagation scenarios, including optical fiber and optical wireless systems. In fiber-based systems, optical fibers support data transmission and can also serve as sensing media, allowing conditions along the link to be monitored by analyzing changes in propagating or backscattered light. For example, high-speed data transmission and distributed vibration sensing have been integrated within the same optical fiber and wavelength channel, demonstrating the joint provision of communication and environmental monitoring \cite{He2023Integrated}. In optical wireless systems, optical signals propagate over wireless links to receivers or interact with targets, enabling the acquisition of user positions, target ranges or other state information alongside data transmission \cite{wen2024optical,chen2025visible}. Differences in propagation media, sensing targets and signal acquisition methods lead to distinct channel characteristics, transceiver configurations and processing requirements in optical fiber and optical wireless systems, necessitating design and evaluation tailored to their respective implementation conditions.

This survey focuses on optical wireless ISAC (OW-ISAC), which jointly supports communication and sensing over wireless optical links. Advances in OWC provide a foundation in light sources, receiver devices and communication processing, while optical positioning, ranging and target detection techniques provide the corresponding sensing capabilities. By coordinating these functions, optical wireless systems can acquire spatial and environmental information while providing data connectivity, and further exploit sensing results to assist beam alignment, user tracking and transmission parameter configuration. Therefore, OW-ISAC provides a path for optical wireless networks to expand from information delivery to coordinated communication and sensing services. This survey examines this integration by reviewing relevant system architectures, key technologies and performance relationships between communication and sensing.

\subsection{Existing OW-ISAC Papers}

\begin{table*}[!t]
\centering
\caption{Comparison of This Work with Previous OW-ISAC Survey, Tutorial, Review and Magazine Papers}
\renewcommand{\arraystretch}{1.5}
\begin{tabular}{ccccccccccc}
\hline
Reference & Year & Type & \makecell{Directive \\ OW-ISAC} & \makecell{Reflective \\ OW-ISAC} & \makecell{Channel \\ modeling} & \makecell{Waveform \\ design} & \makecell{Bidirectional \\ transmission} & \makecell{RIS-aided \\ OW-ISAC} & \makecell{Cooperative \\ OW-ISAC} & \makecell{Power transfer \\ OW-ISAC} \\
\hline
\cite{yang2020integration} & 2020 & Magazine & $\checkmark$ & $\times$ & $\times$ & $\checkmark$ & $\times$ & $\times$ & $\times$ & $\times$ \\ 
\hline
\cite{wang2022internet} & 2022 & Magazine & $\checkmark$ & $\times$ & $\times$ & $\times$ & $\checkmark$ & $\times$ & $\times$ & $\times$ \\ 
\hline
\cite{zhang2023recent} & 2023 & Review & $\checkmark$ & $\times$ & $\times$ & $\checkmark$ & $\times$ & $\times$ & $\times$ & $\times$ \\
\hline
\cite{wen2024optical} & 2024 & Magazine & $\times$ & $\checkmark$ & $\times$ & $\checkmark$ & $\times$ & $\times$ & $\times$ & $\times$ \\
\hline
\cite{liang2024integrated} & 2024 & Review & $\checkmark$ & $\checkmark$ & $\checkmark$ & $\times$ & $\times$ & $\times$ & $\times$ & $\times$ \\
\hline
\cite{chow2024recent} & 2024 & Tutorial & $\checkmark$ & $\times$ & $\checkmark$ & $\checkmark$ & $\times$ & $\times$ & $\times$ & $\times$ \\
\hline
\cite{su2025optical} & 2025 & Review & $\times$ & $\checkmark$ & $\checkmark$ & $\times$ & $\times$ & $\times$ & $\times$ & $\times$ \\
\hline
\cite{khorasgani2026survey} & 2026 & Survey & $\times$ & $\checkmark$ & $\checkmark$ & $\times$ & $\times$ & $\times$ & $\times$ & $\times$ \\
\hline
\cite{mao2026low} & 2026 & Magazine & $\checkmark$ & $\times$ & $\checkmark$ & $\times$ & $\times$ & $\times$ & $\times$ & $\times$ \\
\hline
\cite{mohsan2026optical} & 2026 & Survey & $\checkmark$ & $\checkmark$ & $\times$ & $\checkmark$ & $\times$ & $\times$ & $\times$ & $\times$ \\
\hline
\cite{satai2026underwater} & 2026 & Survey & $\checkmark$ & $\checkmark$ & $\checkmark$ & $\times$ & $\times$ & $\times$ & $\times$ & $\times$ \\
\hline
\cite{chu2026retroreflective} & 2026 & Magazine & $\times$ & $\checkmark$ & $\checkmark$ & $\checkmark$ & $\times$ & $\times$ & $\times$ & $\times$ \\
\hline
This Work & 2026 & Survey & $\checkmark$ & $\checkmark$ & $\checkmark$ & $\checkmark$ & $\checkmark$ & $\checkmark$ & $\checkmark$ & $\checkmark$ \\
\hline
\end{tabular}
\label{tab:survey}
\end{table*}

Table \ref{tab:survey} summarizes a comparison between this work and previous OW-ISAC survey, tutorial, review and magazine papers, providing a foundation for understanding its system architectures and key technologies. Directive OW-ISAC is discussed in \cite{yang2020integration,wang2022internet,zhang2023recent, liang2024integrated,chow2024recent} and \cite{mao2026low, mohsan2026optical,satai2026underwater}. Specifically, \cite{yang2020integration,zhang2023recent,chow2024recent,mohsan2026optical} address waveform design. \cite{ liang2024integrated,chow2024recent, mao2026low,satai2026underwater} cover channel modeling, and \cite{wang2022internet} discusses bidirectional transmission. These works examine the integration of communication and sensing in directive systems from different technical perspectives, providing insights into their operating principles and design requirements. Reflective OW-ISAC is discussed in \cite{wen2024optical,liang2024integrated,su2025optical,khorasgani2026survey} and \cite{mohsan2026optical,satai2026underwater,chu2026retroreflective}. Specifically, \cite{wen2024optical,mohsan2026optical,chu2026retroreflective} address waveform design, while \cite{liang2024integrated,su2025optical,khorasgani2026survey,satai2026underwater,chu2026retroreflective} cover channel modeling. The works in \cite{liang2024integrated,mohsan2026optical,satai2026underwater} consider both directive and reflective systems but differ in technical emphasis: \cite{liang2024integrated} and \cite{satai2026underwater} include channel modeling, whereas \cite{mohsan2026optical} includes waveform design. These publications differ in scope and technical emphasis, providing a basis for comparing different approaches to communication-sensing integration.

Although these publications have examined OW-ISAC from multiple perspectives, their coverage remains distributed across different architectures and technical topics. \cite{chow2024recent,chu2026retroreflective} address both channel modeling and waveform design but focus on directive and reflective systems, respectively. The works in \cite{liang2024integrated,mohsan2026optical,satai2026underwater}, which cover both architectures, also emphasize different technical aspects. Therefore, a systematic review of the propagation characteristics, waveform design requirements and their interrelationships across the two system types within a unified framework remains valuable. Moreover, although bidirectional transmission is discussed in \cite{wang2022internet}, its coverage remains limited among the compared publications, highlighting the need to further examine how bidirectional communication and sensing are coordinated across different OW-ISAC architectures. 

As the research scope expands, reconfigurable intelligent surface (RIS)-aided OW-ISAC, cooperative OW-ISAC and power transfer OW-ISAC also warrant consideration. According to the comparison criteria adopted, these directions have not been systematically covered in the listed publications. Examining them alongside directive and reflective systems can help identify common principles and architectural differences, while clarifying resource-sharing mechanisms and design requirements for communication, sensing and additional functions. Therefore, a comprehensive review of diverse system architectures and integrated functionalities can address gaps in the scope of existing literature. Building on these studies, this paper presents a systematic review of OW-ISAC, covering both directive and reflective architectures and organizing the discussion around key topics such as channel modeling, waveform design and bidirectional transmission. It further considers RIS-aided OW-ISAC, cooperative OW-ISAC and power transfer OW-ISAC, comparing their operating principles, applicable conditions and performance tradeoffs. By bringing major architectures, key technologies and emerging directions into a unified review framework, this paper aims to clarify the relationships among OW-ISAC techniques and inform future research. 

\subsection{Contributions}

This survey provides a systematic analysis of OW-ISAC by connecting system architectures with the physical mechanisms, signal processing methods and resource allocation strategies that support communication and sensing. Its main contributions are summarized as follows:

\begin{itemize}

    \item We introduce the general architecture of OW-ISAC systems, distinguishing directive and reflective systems according to the optical propagation paths used to obtain sensing information. We outline the key technical dimensions of each category and describe their general transceiver architectures, clarifying the roles of the downlink, uplink and reflected links. We further compare the sensing paths and processing locations of the two architectures, providing a foundation for the subsequent review of key technologies.
    
    \item We systematically review channel modeling, waveform design and sensing algorithms for directive and reflective OW-ISAC, emphasizing the relationships among propagation characteristics, waveform structures and sensing observables. For directive systems, we compare sensing methods based on received power, angle, delay differences and phase differences, including hybrid approaches. For reflective systems, we examine reflected-link models, waveforms with different design priorities and parameter estimation using ToF and FMCW. We further analyze how waveform parameters, device constraints, receiver architectures, synchronization and calibration jointly affect data recovery and sensing estimation, clarifying the applicability and communication–sensing tradeoffs of different approaches.

    \item We review communication–sensing multiplexing in directive OW-ISAC and bidirectional transmission in reflective systems, and compare multiple-access schemes for both architectures. We distinguish functional multiplexing, uplink–downlink separation, coordinated reception of uplink communication and sensing echoes, and multiuser resource allocation. We examine the associated resource overheads, synchronization requirements, isolation capabilities, and receiver dynamic range constraints, and clarify the differences among communication user separation, resolution of multiple target echoes, and echo-to-user association.

    \item We extend the review to cooperative OW-ISAC, RIS-aided OW-ISAC and power transfer OW-ISAC, comparing their mechanisms for information sharing, optical propagation control and energy harvesting. For cooperative systems, we examine communication-assisted sensing, sensing-assisted communication and the conditions for iterative cooperation. For RIS-aided systems, we compare optical architectures and their joint configuration requirements for communication and sensing. For systems integrating power transfer, we connect receiver selection with signal splitting and waveform design, clarifying how receiver bandwidth and transmitter dynamic range constrain the coordination of communication, sensing and energy harvesting.
    
    \item We examine the key challenges and future research directions for practical OW-ISAC deployment from four perspectives: mobility, networking, underwater and air–water scenarios, intelligence and security. Specifically, we discuss the continuity of sensing observations and link tracking in mobile scenarios, measurement fusion and coordination overhead in cooperation among nodes, environmental adaptation and closed-loop reliability in learning-assisted systems, and the trustworthiness of sensing information, control authorization, and privacy protection. We further examine the interdependencies among optical observations, information exchange and control decisions, highlighting the need to jointly consider communication continuity, sensing quality and system overhead in future designs and experimental validation. These discussions provide guidance for developing reliable and deployable OW-ISAC systems.

\end{itemize}

The remainder of this survey is organized as follows. Section~II introduces the system model. Sections~III and~IV review directive and reflective OW-ISAC systems, respectively, and summarize the corresponding design lessons. Section~V examines other emerging OW-ISAC systems, including cooperative approaches, RIS-aided architectures and systems integrating power transfer. Section~VI discusses the challenges and future directions. Finally, Section~VII concludes the survey.

\section{System Model}

\begin{figure*}[t!]
\centering
{\includegraphics[width=1.6\columnwidth]{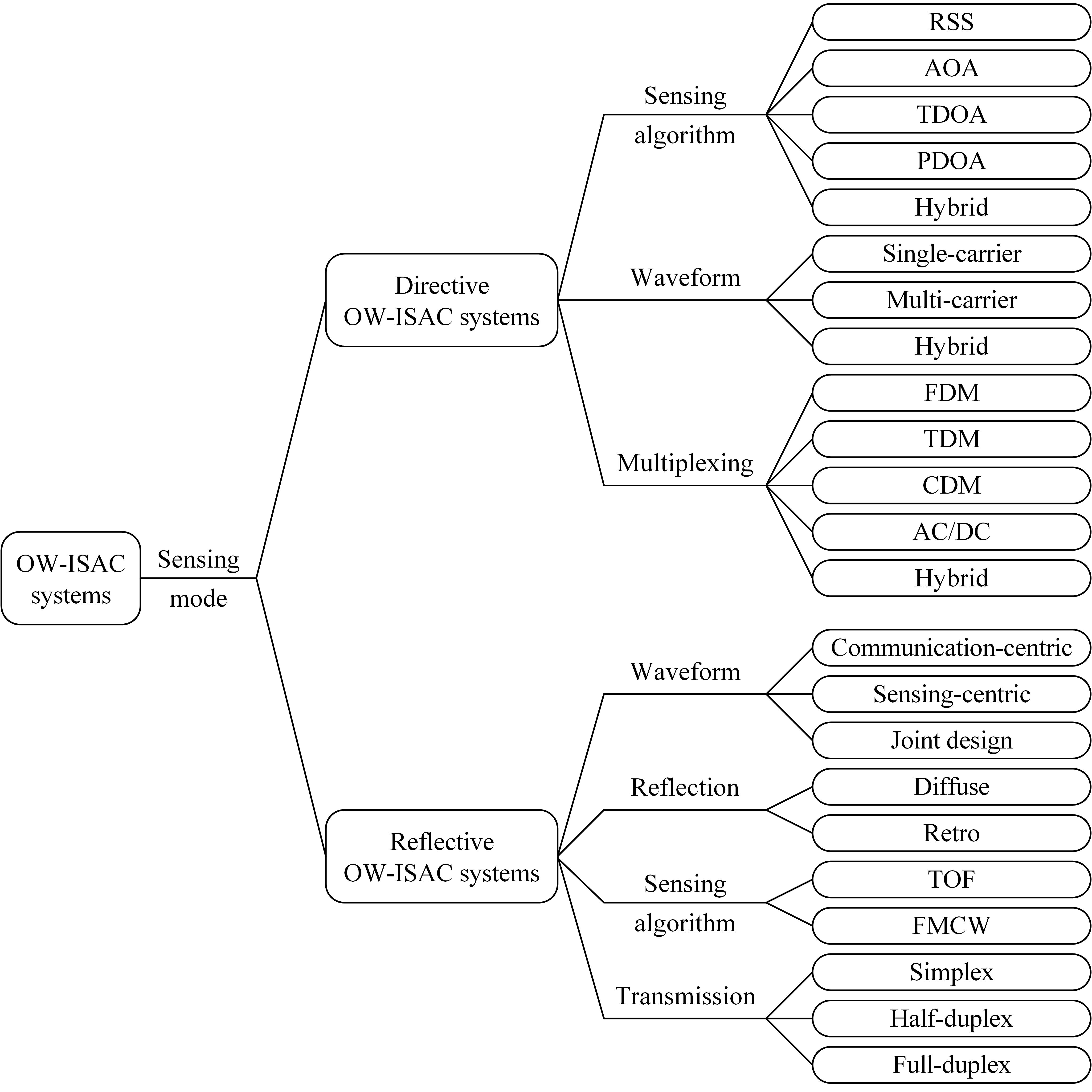}} 
\caption{Taxonomy of OW-ISAC systems.}
\label{fig:Taxonomy}
\end{figure*}

OW-ISAC enables information transmission and target sensing by sharing optical signals, transceiver hardware, or transmission resources. The communication function primarily supports user data transmission, while the sensing function exploits spatial information conveyed by optical signals during propagation to estimate the position, range, orientation, or motion of a target. According to the optical propagation path from which sensing information is obtained, this survey classifies OW-ISAC systems into two categories: directive and reflective, as illustrated in Fig. \ref{fig:Taxonomy}. Specifically, directive OW-ISAC systems perform sensing using optical signals directly received over a communication link, whereas reflective OW-ISAC systems extract sensing information from optical signals returned by the target.

For directive OW-ISAC systems, the main dimensions are sensing algorithm, waveform and multiplexing. Representative sensing algorithms include RSS-based, AOA-based, TDOA-based, PDOA-based and hybrid algorithms. RSS-based methods exploit the relationship between received optical power, propagation distance, irradiance angle and incidence angle to estimate parameters such as the target position. AOA-based methods use the direction of incident light at the receiver to establish angular constraints for positioning. TDOA- and PDOA-based methods establish positioning constraints using differences in signal arrival times and phases, respectively. Hybrid approaches combine complementary observations to improve sensing accuracy or robustness in complex environments. In terms of waveform, directive systems can employ single-carrier, multi-carrier, or hybrid waveforms. Communication and sensing may extract information from the same waveform or use resources organized through different multiplexing approaches, including frequency-division multiplexing (FDM), time-division multiplexing (TDM), code-division multiplexing (CDM), alternating current/direct current (AC/DC) and hybrid approaches. FDM, TDM and CDM separate communication and sensing resources in the frequency, time and code domains, respectively. In the AC/DC approach, the AC component can carry communication data, while the DC component supports positioning based on received optical power. Although this approach can reduce the need for dedicated positioning time slots or subcarriers, communication and sensing remain subject to shared constraints on total optical power, DC bias and transmitter dynamic range. Hybrid multiplexing combines two or more multiplexing approaches to accommodate different system requirements. 

For reflective OW-ISAC systems, the main dimensions are waveform, reflection, sensing algorithm and transmission. In terms of waveform, representative approaches include communication-centric, sensing-centric and joint design. Communication-centric approaches use communication waveforms to support sensing by extracting target information from the reflected signals. Sensing-centric approaches prioritize sensing requirements and incorporate communication data into sensing-oriented waveforms. Joint design considers both functions when optimizing waveform parameters and allocating resources to balance communication and sensing performance. In terms of reflection, reflective systems can employ diffuse reflection or retroreflection. Diffuse reflection scatters incident light in multiple directions, whereas retroreflection directs it approximately back toward its source. Representative sensing algorithms are based on ToF and FMCW. TOF-based methods estimate target range by measuring the propagation delay of the returned optical signal. FMCW-based methods estimate range by extracting the beat frequency associated with the delay between a reference signal and the returned frequency-modulated signal. In terms of transmission, reflective systems can operate in simplex, half-duplex, or full-duplex mode. Simplex transmission supports communication in one direction, whereas half-duplex transmission supports both directions at different times. Full-duplex transmission enables simultaneous downlink and uplink communication, provided that sufficient signal separation or interference mitigation is achieved. These aspects of directive and reflective OW-ISAC systems are discussed in detail in Sections III and IV, respectively.

\begin{figure*}[t!]
\centering
{\includegraphics[width=1.4\columnwidth]{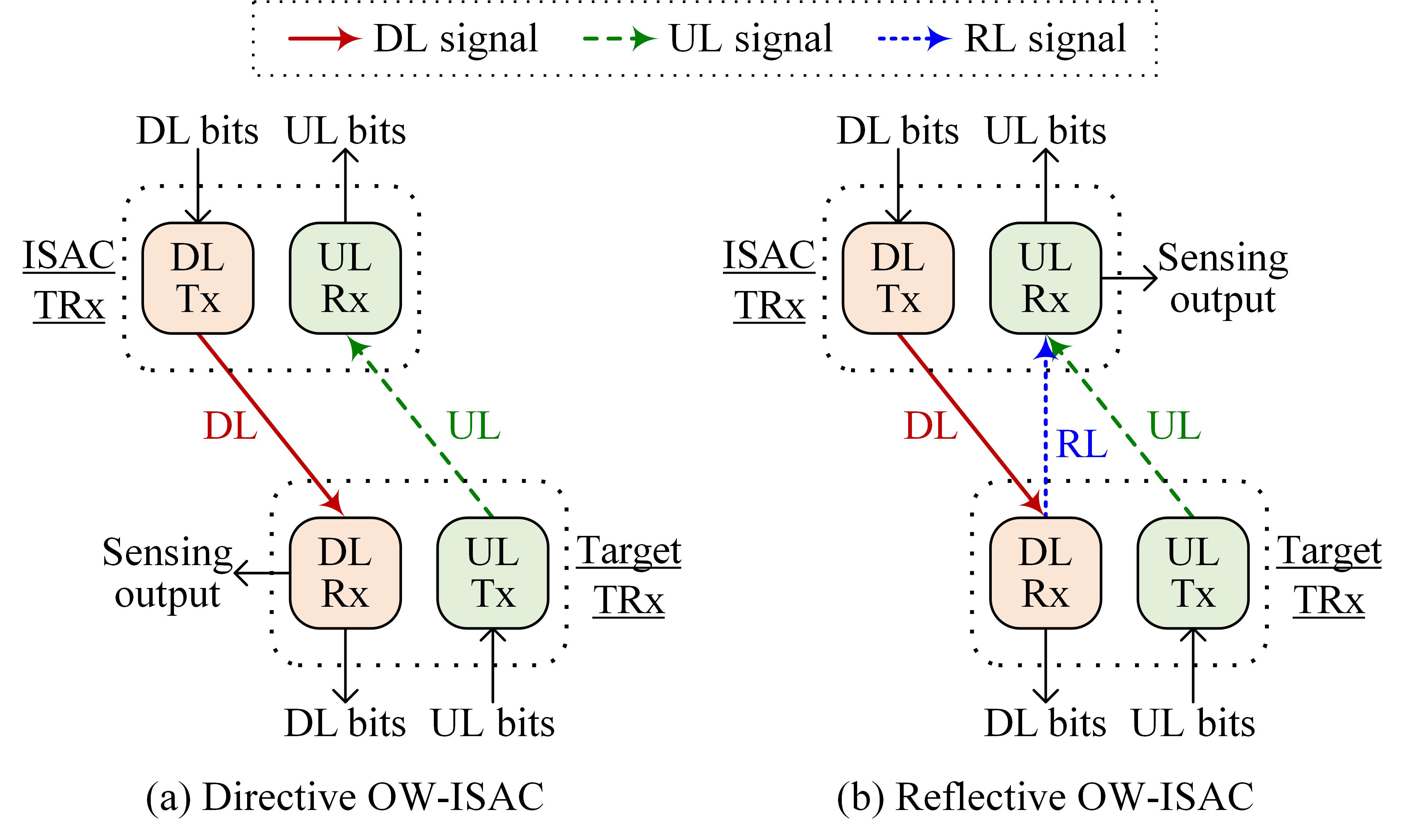}} 
\caption{General architecture of OW-ISAC systems: (a) directive OW-ISAC and (b) reflective OW-ISAC. DL: downlink; UL: uplink; RL: reflective link.}
\label{fig:Architecture}
\end{figure*}

Fig.~\ref{fig:Architecture} illustrates the general architectures of directive and reflective OW-ISAC systems. Both architectures consist of an ISAC transceiver (ISAC TRx) and a target transceiver (Target TRx). The ISAC TRx comprises a downlink transmitter (DL Tx) and an uplink receiver (UL Rx), while the Target TRx contains a downlink receiver (DL Rx) and an uplink transmitter (UL Tx). The red solid, green dashed and blue dotted arrows represent the DL, UL and reflected-link (RL) signals, respectively. Both architectures support downlink and uplink data transmission, but differ primarily in the propagation path used for sensing and the location at which the sensing output is obtained. 

\subsubsection{Directive OW-ISAC system}

In a directive OW-ISAC system, as shown in Fig.~\ref{fig:Architecture}(a), DL bits are fed into the DL Tx, where modulation and electrical-to-optical conversion generate an optical signal for transmission to the target over the DL. The DL Rx processes the received signal to recover the DL bits and extract observations related to the spatial state of the target for sensing parameter estimation. The same received signal therefore supports both communication and sensing, with the sensing output obtained at the target-side DL Rx. Meanwhile, UL bits are fed into the UL Tx to generate an uplink optical signal. This signal propagates along the green dashed path to the UL Rx, where it is demodulated to recover the UL bits. Therefore, the directive architecture can support bidirectional communication while performing sensing at the target. The DL and UL arrows indicate the directions of data transmission, while whether the two links operate simultaneously depends on the duplexing scheme. If the infrastructure requires access to the sensing results, the target can report them through the UL.

\subsubsection{Reflective OW-ISAC system}

In a reflective OW-ISAC system, as shown in Fig.~\ref{fig:Architecture}(b), downlink communication follows essentially the same process as in the directive OW-ISAC architecture: the ISAC TRx sends an optical signal carrying DL data and the DL Rx receives the signal and recovers the DL bits. The difference is that, after illuminating the target, part of the optical signal is returned to the ISAC TRx by the target surface or an associated reflector, forming the RL indicated by the blue dotted arrow. The UL Rx at the ISAC TRx processes the returned signal to extract information about the target range or other spatial parameters. Therefore, the sensing output is obtained at the ISAC-side UL Rx. The reflected sensing signal undergoes two-way propagation from the ISAC TRx to the target and then back to the ISAC TRx. Its delay and amplitude depend on the propagation geometry, target reflection characteristics and optical collection conditions. The blue RL represents reflection from the target reflector, rather than from the DL Rx itself. Moreover, the uplink communication signal and the reflected sensing signal are distinct in the reflective architecture. The green UL signal is generated by the UL Tx, whereas the blue RL signal results from reflection of the DL signal and provides sensing information. Both signals are directed to the UL Rx, indicating that the UL Rx supports both uplink communication reception and reflected-signal sensing. Practical implementations may use shared or separate receiving channels, with appropriate signal separation to mitigate interference between the two signals.

\section{Directive OW-ISAC Systems}

Directive OW-ISAC systems perform data transmission and sensing over the LOS link between the transmitter and the target. This section reviews channel modeling, waveform design, sensing algorithms, multiplexing and multiple access, followed by a summary and lessons learned. 

\begin{figure*}[t!]
\centering
{\includegraphics[width=2\columnwidth]{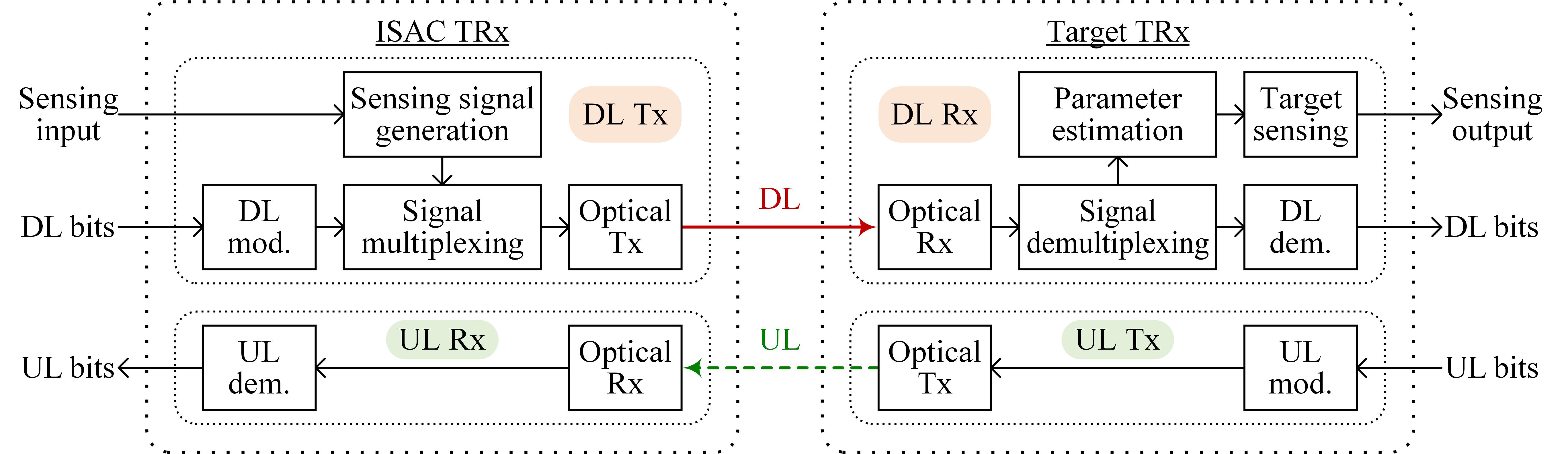}} 
\caption{Schematic diagram of a general directive OW-ISAC system. mod.: modulation; dem.: demodulation.}
\label{fig:Directive}
\end{figure*}

Fig.~\ref{fig:Directive} illustrates the schematic diagram of a general directive OW-ISAC system, comprising an ISAC TRx and a target TRx. The ISAC TRx transmits DL optical signals supporting both communication and sensing, while receiving UL communication signals actively transmitted by the target TRx. The target TRx receives the DL optical signals to recover communication data and perform sensing, and transmits UL communication signals to the ISAC TRx. At the ISAC TRx, The sensing input and DL bits are processed by the sensing signal generation and DL modulation, respectively, to produce a known probing waveform and a DL communication signal, which are then combined by the signal multiplexing according to the adopted waveform design and resource allocation scheme. The combined electrical signal is then fed into the optical Tx, which performs electrical-to-optical conversion and transmits the resulting optical signal to the target TRx over the DL. Thus, the DL optical signal simultaneously conveys communication data and provides a probing waveform for sensing. 

At the target TRx, the optical Rx converts the received DL optical signal into an electrical signal, which is separated into communication and sensing components by the signal demultiplexing. DL demodulation recovers the DL bits, while parameter estimation extracts relevant parameters from the sensing component for the target sensing to generate the sensing output. For UL transmission, the target TRx modulates the UL bits and converts the resulting electrical signal into an optical signal for transmission to the ISAC TRx. The ISAC TRx then performs optical-to-electrical conversion and UL demodulation to recover the UL bits.

\subsection{Channel Modeling}

Channel models for directive OW-ISAC must provide the power budget and frequency response required by the communication link while preserving information from which terminal geometry can be inferred for state estimation. Under LOS conditions, the received optical power is described by the Lambertian radiation model. For a light source with a half-power semi-angle of $\Phi_{1/2}$ and a PD with an effective receiving area of $A_{\rm PD}$, the LOS DC channel gain is given by

\begin{equation}
H_{\mathrm{LOS}}(0)
=
\left\{
\begin{array}{l}
\displaystyle
\frac{A_{\mathrm{PD}}(m+1)}{2\pi d^{2}}
\cos^{m}(\phi)\cos(\psi)g(\psi),
\\[4pt]
\text{for } 0\le\psi\le\Psi_{\mathrm{FOV}},
\\[4pt]
0,\quad \text{otherwise}.
\end{array}
\right.
\label{eq:los_channel}
\end{equation}
where $m=-\ln 2/\ln(\cos\Phi_{1/2})$ is the Lambertian order, $d$ is the transmitter--receiver distance, $\phi$ is the irradiance angle, $\psi$ is the incidence angle, $g(\psi)$ denotes the gain of the optical filter and concentrator, and $\Psi_{\rm FOV}$ is the receiver FOV \cite{lin2016indoor,mathias20183,ma2023robust,xie2024single}. This analytical relationship between received power, distance, and angles underpins RSS-based ranging and positioning. In a two-dimensional scenario with known receiver height and orientation, distances can be estimated from the received powers of at least three noncollinear light sources, and the target coordinates can then be determined through trilateration \cite{yang2019reinforcement,shi2022joint,ma2023robust,wang2024integrated}.

In indoor environments, reflections from walls and other surfaces also introduce NLOS propagation paths. Assuming Lambertian diffuse reflection and considering only first-order reflections, the NLOS DC channel gain is given by \cite{Komine2004Fundamental}.
\begin{equation}
H_{\mathrm{NLOS}(0)} =
\begin{cases}
\begin{gathered}
\displaystyle
\int
\frac{(m+1)\varepsilon A_{\mathrm{PD}}}
     {2\pi^2 d_1^2 d_2^2}
\cos^m(\phi_1)\cos(\alpha)
\\[2pt]
\displaystyle
{}\times \cos(\beta)\cos(\psi_2)g(\psi_2) \mathrm{d}A_w, \\
\text{for } 0 \leq \theta \leq \Psi_{\rm FOV},
\end{gathered}
\\[6pt]
0,\quad \text{otherwise}.
\end{cases}
\label{eq:NLOS_DC_gain}
\end{equation}
where $\varepsilon$ is the surface reflectance. $d_1$ and $d_2$ are the LED-to-wall and wall-to-PD distances, respectively. $\phi_1$ and $\psi_2$ are the irradiance angle at the LED and the incidence angle at the PD along the
reflected path. At the wall, $\alpha$ and $\beta$ are the incidence and departure angles measured from the surface normal. $\mathrm{d}A_w$ denotes a differential area element on the reflecting wall. Neglecting higher-order reflections, the total DC channel gain is approximated by $H(0)\approx H_{\mathrm{LOS}}(0)+H_{\mathrm{NLOS}}(0)$. 

When the system bandwidth is extended to support multicarrier formats, or wall reflections are present, a single LOS gain is no longer sufficient to characterize the received signal. Multipath components introduce frequency selectivity across OFDM subcarriers, making channel estimation a processing step shared by communication equalization and positioning. In visible light positioning and communication (VLPC) systems employing DC-biased optical OFDM (DCO-OFDM), the channel impulse response is decomposed into an LOS component and multiple NLOS reflection components. Delay-domain radar sensing separates the direct and reflected paths, thereby improving positioning robustness in multipath environments \cite{xu2025integrated}. For asymmetrically clipped optical OFDM (ACO-OFDM) systems, blind channel estimation is used to correct the signal features employed for positioning when they are distorted by LED bandwidth limitations and NLOS interference \cite{long2026blind}. Both approaches recognize that the frequency response of a wideband channel is no longer merely an equalization target; its estimate directly contributes to position estimation.

Meanwhile, terminal motion, orientation tilt and link blockage disrupt the deterministic mapping between position and received power, requiring channel models to explicitly characterize the propagation of estimation errors. Robust power allocation frameworks characterize the relationship between random positioning errors and channel state information (CSI) errors, allocating resources to minimize the Cram\'{e}r--Rao lower bound (CRLB) on positioning errors subject to communication rate outage probability and power constraints. This coordinates communication and positioning performance in the presence of estimation uncertainty \cite{ma2023robust}. Decision-feedback channel estimation (DFCE) for mobile terminals continuously updates dynamic CSI to support both communication detection and position estimation. In the multiple-input single-output (MISO) and multiple-input multiple-output (MIMO) simulation scenarios considered, when the terminal moves at 1 m/s, the bit error rate does not exceed $1.3\times10^{-2}$ and the mean positioning error remains at the centimeter level \cite{wang2024integrated}. Furthermore, underwater optical links must account for the effect of medium attenuation on received optical power \cite{zhang2023optical,zhang2024real}. Angle-diversity receivers additionally require the directional responses of individual receiving elements to be characterized \cite{zhang2024real}.

\subsection{Waveform Design}

Waveforms for directive OW-ISAC must carry both communication data and sensing signals. The central design tradeoff is that communication seeks spectral efficiency and reliable data delivery, whereas sensing requires the received signal to retain sufficient information to distinguish changes in position, angle, or channel state. Early systems mainly employed single-carrier formats, such as on--off keying (OOK) and pulse-position modulation (PPM), using pulse position, amplitude, or additional code sequences to construct distinguishable signal structures. These waveforms offer simple hardware and straightforward correlation processing, making them suitable for power-constrained scenarios. In the MIMO-PPM framework, pulse positions convey bits and serve as references for arrival-time measurements, allowing the same signal to support communication and TDOA positioning \cite{biagi2015last}. Code-division systems combine OOK with spreading codes to distinguish communication and positioning signals \cite{chen2021integrated,chen2022performance,chen2022integrated,yu2023multi}. Systems employing modified Gold codes instead use four-level pulse-amplitude modulation (PAM4), extending code-division access to polymer optical fiber transmission \cite{yin2026pof}. Single-carrier waveforms offer limited signal dimensions: as the number of users or the data rate increases, communication data resources directly compete with the signal structures required for sensing.

Multicarrier waveforms provide finer spectral control through subcarrier allocation. DCO-OFDM subcarriers can carry both data and positioning reference signals \cite{lin2016indoor,mathias20183,yang2019reinforcement,nie2025adaptive}. Filter bank multicarrier (FBMC) offers sharper out-of-band suppression to reduce interference between adjacent subbands, supporting more compact spectral allocation for communication and positioning \cite{yang2017integrated,yang2018demonstration,yang2020coordinated}. Multiband carrierless amplitude and phase modulation ($m$-CAP) further organizes communication and sensing information across multiple bandpass subbands, with related studies progressing from simulation to experimental validation \cite{shi2022joint,shi2024experimental}. Specifically, the simulations in \cite{shi2022joint}, conducted at an indoor illuminance of 300--500 lux, achieve continuous data connectivity at 32 Mbps, with 90\% of positioning errors below 7.17 cm. Accordingly, the design question shifts from selecting a modulation format to determining which subcarriers carry communication data and which subbands must retain sufficient sensing observability, while controlling the peak-to-average power ratio (PAPR) and respecting the LED linear dynamic range.

Joint waveforms further integrate sensing and communication within the same optical waveform. An alternating-current (AC)/DC structure uses the DC and AC components of an IM/DD signal to convey sensing and communication information, respectively. Related studies investigate joint waveform design and power allocation for positioning and communication \cite{ma2023waveform,nie2025adaptive}. In non-orthogonal multiple access (NOMA)-VLPC systems, the DC component supports positioning and the AC component carries data, combining AC/DC multiplexing with non-orthogonal multiuser access \cite{yang2026design}. Adaptive OFDM adjusts transmission parameters according to position and channel state to accommodate mobility and random orientation changes \cite{yang2023advanced}. Joint waveforms reduce the need for dedicated time--frequency resources, but both functions remain constrained by the total optical power and LED dynamic range. Waveform design must satisfy the real-valued and nonnegative constraints of IM/DD. Different schemes should be compared under identical illumination, received optical power and observation duration to distinguish the contributions of waveform structure from those of resource allocation.

\subsection{Sensing Algorithms}

Sensing algorithms for directive OW-ISAC extract observations that support positioning from the received signal. The choice of observations determines hardware requirements, synchronization requirements, and positioning accuracy, and fundamentally involves a tradeoff between observability and system overhead.

RSS is the most widely used observation because it can be obtained directly from the received communication signal power without additional high-speed synchronization or dedicated angle-measurement devices. RSS observations have been used in orthogonal frequency-division multiple access (OFDMA), FBMC, $m$-CAP and AC/DC systems, although the positioning methods differ across studies \cite{lin2016indoor,yang2019reinforcement,yang2019qos,nassiri2020hybrid,shi2022joint,ma2022optimal,ma2023robust,ma2023waveform,zhang2023optical,jin2024sic,wang2024integrated,shi2024experimental,xie2024single,xu2025integrated,long2026blind,nie2025adaptive,yang2026design,yin2026pof}. In two-dimensional scenarios with known height and orientation, distance observations from multiple noncollinear LEDs can be used for trilateration \cite{yang2019reinforcement,shi2022joint,ma2023robust,wang2024integrated}. Fingerprint matching and single-source positioning with multiple receiving elements use different approaches to obtain spatial information \cite{nassiri2020hybrid,jin2024sic,xie2024single}. The main limitation of RSS is that received power depends jointly on transmit power, distance, orientation tilt, blockage and multipath, making position changes difficult to distinguish from other channel variations. To address this coupling, robust resource allocation characterizes the propagation of positioning errors into CSI errors and optimizes the positioning CRLB subject to rate outage probability and power constraints \cite{ma2023robust}. In mobile scenarios, DFCE continuously updates CSI to track dynamic changes \cite{wang2024integrated}. AOA provides spatial geometric constraints independent of power by detecting the direction of incident light. In OFDM-based VLC systems, weighted AOA and RSS form a two-stage positioning procedure: angular information first provides a coarse position estimate to narrow the search region, followed by fine positioning using RSS, enabling three-dimensional position estimation with multiple LEDs \cite{mathias20183}. Angle-diversity receivers use angular observations from multiple receivers for real-time underwater positioning \cite{zhang2024real}. AOA does not rely on a deterministic distance--power mapping and is relatively robust to transmit-power fluctuations, but requires a receiver array or angle-diversity optical structure. TDOA and PDOA establish independent geometric constraints through time or phase observations. TDOA positioning measures relative delays between signals from different LEDs, with delay resolution determined by pulse bandwidth and synchronization accuracy \cite{biagi2015last}. PDOA and differential PDOA (DPDOA) establish positioning constraints using phase differences in the received signals. In FBMC systems employing subcarrier multiplexing (FBMC-SCM), dedicated positioning subbands estimate position by comparing phase differences between signals from different LEDs \cite{yang2017integrated}. DPDOA processing for mobile terminals addresses random tilt and continuous motion \cite{yang2023advanced}. The resolution of time observations is limited by system bandwidth and requires sufficiently precise timing synchronization among light sources. Phase observations are more sensitive to intersignal phase stability, multipath and frequency drift.

When a single observation cannot distinguish position changes from channel disturbances, fusion of multiple observations offers a complementary approach. AOA and RSS exploit complementary direction and power information to strengthen three-dimensional geometric constraints \cite{mathias20183}. Combining RSS with pedestrian dead reckoning (PDR) maintains continuity in position estimation when the optical link temporarily becomes unreliable \cite{yang2019qos}. Fingerprinting directly exploits spatial signal patterns, incorporating environmental effects that are difficult to model analytically into the observation features \cite{nassiri2020hybrid}. DPDOA designs for randomly tilted and mobile terminals likewise indicate that sensing processing must match the nature of state variations \cite{yang2023advanced}. These approaches do more than simply add sensing information: they exploit differences in the sensitivity of different observations to the same disturbance, reducing dependence on any single idealized model.

Furthermore, the boundary between sensing and channel estimation is becoming less distinct. DFCE in mobile systems enables dynamic CSI to support both data detection and position estimation \cite{wang2024integrated}. Blind channel estimation enhances positioning performance in ACO-OFDM systems \cite{long2026blind}. Systems employing OFDM radar sensing distinguish propagation paths through delay-domain channel estimation and use CSI obtained with sensing assistance for communication data detection \cite{xu2025integrated}. Thus, sensing algorithms for directive OW-ISAC are evolving from extracting a single positioning observable to exploiting more complete channel state information. The corresponding design question shifts from choosing RSS, AOA, or PDOA to identifying which observations provide new, independent information under a given waveform, hardware configuration, and propagation condition, and whether this information justifies the associated synchronization, calibration, and computational overhead.

\subsection{Multiplexing}

\begin{figure}[t!]
\centering
{\includegraphics[width=1\columnwidth]{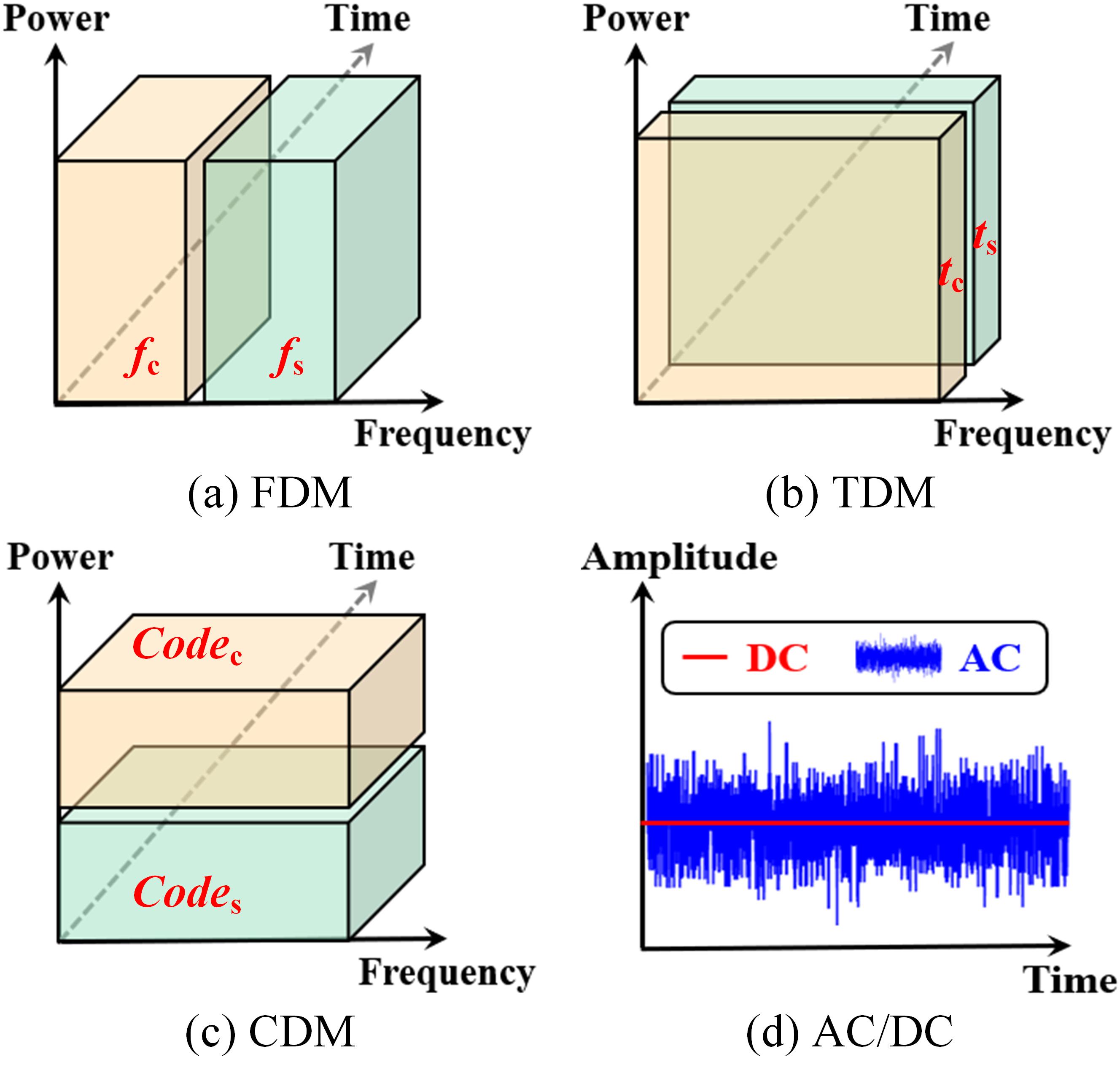}} 
\caption{Illustration of four types of multiplexing schemes: (a) FDM, (b) TDM, (c) CDM, and (d) AC/DC.}
\label{fig:Multiplexing}
\end{figure}

Multiplexing primarily addresses how communication and sensing share limited optical wireless resources. As illustrated in Fig.~\ref{fig:Multiplexing}, directive OW-ISAC systems mainly separate or share the two functions across four dimensions: frequency, time, code and optical power.

\subsubsection{FDM}
 
FDM was the most common approach in early systems, assigning different subcarriers or frequency bands to communication and positioning signals \cite{biagi2015last,lin2016indoor,yang2017integrated,mathias20183,yang2018demonstration,yang2019reinforcement,yang2019qos,nassiri2020hybrid,yang2020coordinated}. DCO-OFDM and FBMC naturally support frequency-domain separation, allowing the two functions to be readily separated at the receiver. However, reserving spectrum for sensing directly reduces the resources available for communication. Filter banks in FBMC reduce guard bands and out-of-band interference \cite{yang2017integrated,yang2018demonstration,yang2020coordinated}, while subcarrier and power allocation subject to positioning constraints \cite{yang2019reinforcement,ma2023robust} addresses the same issue: reducing the spectral cost of functional separation while retaining sensing observations.

\subsubsection{TDM}

TDM assigns communication and sensing tasks to different time intervals \cite{ma2022optimal,zhang2023optical,xie2024single}. Temporal separation places fewer demands on spectral structure and intercode interference, but the sensing update rate directly competes with the communication duty cycle. Periodic positioning can maintain service in static or low-mobility scenarios. As terminal mobility increases, however, the same update interval may leave a position estimate outdated before the next communication decision. TDM design must therefore match the sensing update period to the rate of change in the user state.

\subsubsection{CDM}

CDM distinguishes different information through code structures within the same time--frequency resources \cite{chen2021integrated,chen2022performance,chen2022integrated,yu2023multi,yin2026pof}. Compared with FDM and TDM, CDM reduces explicit time--frequency resource separation but shifts the design burden to code correlation, synchronization errors, and multiuser interference. Zero-correlation-zone (ZCZ), orthogonal zero-correlation-zone (OZCZ), Walsh, and Gold codes do more than provide alternative waveforms: they introduce an additional dimension for signal separation in the correlation domain. The effectiveness of CDM therefore depends on whether the code space retains sufficient discrimination as the number of users and synchronization errors increase.

\subsubsection{AC/DC}

AC/DC multiplexing uses the DC bias and AC modulation components of IM/DD signals to organize communication and sensing within the same time--frequency resources and optical waveform \cite{ma2023waveform,nie2025adaptive}. This approach reduces the need for dedicated time--frequency resources, but both functions remain subject to the total optical power, illumination requirements, and LED linear dynamic range. The four multiplexing approaches differ in the dimension used for functional separation: FDM and TDM use explicit resource partitioning to simplify receiver separation; CDM uses correlation-domain discrimination to enable time--frequency sharing; and AC/DC multiplexing uses optical-power-domain separation to enable sharing within a waveform.

\subsection{Multiple Access}

Whereas multiplexing addresses the resource relationship between communication and sensing, multiple access determines how multiple users share the same OW-ISAC system.

Early multiuser schemes mainly separated users through orthogonal resources in the spatial, frequency, or code domains \cite{biagi2015last,yang2019reinforcement,chen2022integrated}. Examples include spatial access assisted by user positions and multiuser communication and positioning supported by different subcarriers or code sequences. The key issue at this stage was not simply avoiding interference between users, but ensuring that user access, scheduling, and resource allocation jointly satisfied communication quality-of-service (QoS) and positioning accuracy requirements. Accordingly, position and channel state began to evolve from conventional sensing outputs into inputs for multiuser resource management \cite{yang2019qos,yang2020coordinated}. Orthogonal multiple access has consequently progressed from static resource partitioning to coordinated allocation informed by position and QoS. Multiple-access design in directive OW-ISAC is thus becoming a system-level resource management problem subject to joint communication and sensing constraints, rather than a communication-layer problem independent of sensing. Space-division multiple access (SDMA) uses multiple-antenna structures and user positions for spatial beam allocation, making user position both a sensing output and an input to spatial scheduling \cite{biagi2015last}. Code-division multiple access (CDMA) assigns different spreading sequences to different users, with the code structure determining the level of multiuser interference. OZCZ codes eliminate asynchronous multiple-access interference through zero-correlation-zone design \cite{chen2021integrated}. Comparative studies of ZCZ and modified Walsh codes show that different code structures and parameters affect positioning accuracy and bit error rate \cite{chen2022performance,chen2022integrated}. Polymer optical fiber systems employing modified Gold codes extend CDMA to specialized transmission media \cite{yin2026pof}. Time-division multiple access (TDMA) assigns different time slots to different users, alternating communication and positioning slots within the frame structure, and offers the simplest structure \cite{zhang2023optical}. A common feature of orthogonal multiple access is that user access and resource allocation jointly satisfy communication QoS and positioning accuracy requirements, with position and CSI evolving from sensing outputs into inputs for multiuser scheduling.

To further improve user multiplexing efficiency under limited optical wireless resources, recent studies have introduced NOMA, allowing multiple users to share the same time--frequency resources to improve spectral efficiency. Compared with orthogonal multiple access, NOMA reduces efficiency losses caused by strict resource partitioning but introduces stronger interference between users and additional power allocation and receiver detection challenges. For example, a two-user NOMA-based visible light communication and positioning (VLCP) system without successive interference cancellation (SIC), termed a SIC-free system, uses adaptive feedback thresholds to suppress error propagation and jointly optimizes user power allocation and filter parameters to improve communication and positioning performance \cite{jin2024sic}. Another class of NOMA-VLPC systems uses the DC component for positioning and the AC component for data transmission, combining AC/DC functional multiplexing with non-orthogonal multiuser access and analyzing power allocation for positioning and communication \cite{yang2026design}. NOMA reduces efficiency losses caused by strict resource partitioning but introduces stronger interference between users and power allocation challenges: power-domain allocation jointly determines communication detection thresholds and the distinguishability of RSS-based positioning observations, and strong user signals may mask the positioning observations of weak users. NOMA design therefore requires a joint tradeoff between communication spectral efficiency and the distinguishability of sensing observations from multiple users.

Overall, multiple access in directive OW-ISAC is progressing from orthogonal user separation toward coordinated resource allocation informed by position and channel state, and further toward non-orthogonal sharing among multiple users. Its central objective is shifting from simply increasing the number of supported users or the aggregate communication rate to jointly maintaining communication quality, user distinguishability, and sensing performance in the presence of multiuser interference.

\subsection{Summary and Lessons Learned}

\begin{table*}[!t]
\centering
\caption{Representative Directive OW-ISAC Systems}
\renewcommand{\arraystretch}{1.5}
\begin{tabular}{cccccccc}
\hline
Reference & Year & Waveform & Sensing algorithm & Sensing output & Multiplexing & Multiple access & Evaluation \\
\hline
\cite{biagi2015last} & 2015 & PPM & RSS-TDOA & 2D position & FDM & SDMA & Simulation\\
\hline
\cite{lin2016indoor} & 2016 & DCO-OFDM & RSS & 2D position & FDM & - & Experiment\\
\hline
\cite{yang2017integrated} & 2017 & DCO-FBMC & PDOA & 2D position & FDM & - & Simulation\\
\hline
\cite{mathias20183} & 2018 & DCO-OFDM & AoA-RSS & 3D position & FDM & - & Simulation\\
\hline
\cite{yang2018demonstration} & 2018 & DCO-FBMC & PDOA & 2D position & FDM & - & Experiment\\
\hline
\cite{yang2019reinforcement} & 2019 & DCO-OFDM & RSS & 2D position & FDM & OFDMA & Simulation\\
\hline
\cite{yang2019qos} & 2019 & DCO-FBMC & RSS-PDR & 2D position & FDM & OFDMA & Simulation\\
\hline
\cite{nassiri2020hybrid} & 2020 & $m$-CAP & RSS & 2D position & FDM & - & Simulation\\
\hline
\cite{yang2020coordinated} & 2020 & DCO-FBMC & PDOA & 2D position & FDM & OFDMA & Simulation\\
\hline
\cite{chen2021integrated} & 2021 & OZCZ-OOK & RSS & 2D position & CDM & CDMA & Experiment\\
\hline
\cite{shi2022joint} & 2022 & $m$-CAP & RSS & 2D position & FDM & - & Simulation\\
\hline
\cite{ma2022optimal} & 2022 & - & RSS & 3D position & TDM & - & Simulation\\
\hline
\cite{chen2022performance} & 2022 & ZCC/OZCZ-OOK & RSS & 2D position & CDM & CDMA & Simulation\\
\hline
\cite{chen2022integrated} & 2022 & ZCZ/Walsh code-OOK & RSS & 2D position & CDM & CDMA & Experiment\\
\hline
\cite{yu2023multi} & 2023 & Walsh-Hadamard code-OOK & RSS & 2D position & CDM & CDMA & Simulation\\
\hline
\cite{ma2023robust} & 2023 & - & RSS & 3D position & FDM & - & Simulation\\
\hline
\cite{ma2023waveform} & 2023 & OOK & RSS & 3D position & AC/DC & - & Simulation\\
\hline
\cite{zhang2023optical} & 2023 & OOK/PAM4 & RSS & 2D position & TDM & TDMA & Experiment\\
\hline
\cite{yang2023advanced} & 2023 & Adaptive OFDM & DPDOA & 3D position & FDM & - & Experiment\\
\hline
\cite{jin2024sic} & 2024 & OOK & RSSR & 2D position & - & NOMA & Simulation\\
\hline
\cite{wang2024integrated} & 2024 & DCO-OFDM & RSS & 2D position & FDM & - & Simulation\\
\hline
\cite{shi2024experimental} & 2024 & $m$-CAP & RSS & 2D position & FDM & - & Experiment\\
\hline
\cite{xie2024single} & 2024 &MLS-BPSK & RSS & 2D position & TDM & - & Experiment\\
\hline
\cite{zhang2024real} & 2024 & PPM & AOA & Angle & - & - & Experiment\\
\hline
\cite{xu2025integrated} & 2025 & DCO-OFDM & RSS & 2D position & FDM & - & Simulation\\
\hline
\cite{long2026blind} & 2026 & ACO-OFDM & RSS & 2D position & FDM & - & Simulation\\
\hline
\cite{nie2025adaptive} & 2025 & ADCO-OFDM & RSS & 2D position & AC/DC & - & Simulation\\
\hline
\cite{yang2026design} & 2026 & Biphase sequence & RSS & 2D position & AC/DC & NOMA & Simulation\\
\hline
\cite{yin2026pof} & 2026 & Gold code-PAM4 & RSS & 2D position & CDM & CDMA & Experiment\\
\hline
\end{tabular}
\label{tab:DO}
\end{table*}

Table~\ref{tab:DO} summarizes representative studies on directive OW-ISAC. The Lambertian LOS model remains the foundation of channel modeling, while multipath separation, dynamic CSI updates, and CRLB-based robust design address multipath effects, terminal mobility, and estimation uncertainty, respectively. Waveforms have evolved from single-carrier OOK/PPM to multicarrier DCO-OFDM/FBMC/$m$-CAP, and subsequently to AC/DC joint waveforms. RSS remains dominant because of its low hardware overhead, whereas AOA and TDOA/PDOA provide independent geometric constraints, and fusion of multiple observations improves robustness in complex environments. FDM is the most mature multiplexing approach, while CDM and AC/DC extend resource sharing in the code and optical power domains, respectively. Orthogonal multiple access has been experimentally validated, and NOMA is emerging as a new direction for improving spectral efficiency.

Channel model complexity should be determined by the subsequent design task. Lambertian model parameters and optical gain determine the geometric dependence of received power, making this model suitable for closed-form analysis in static indoor scenarios. When multipath, mobility, or device bandwidth invalidates the deterministic mapping, channel estimation must support both communication equalization and positioning, and CSI uncertainty must be explicitly modeled and incorporated into resource optimization.

Waveform design should jointly consider data transmission, sensing processing, and device operating range. Single-carrier waveforms offer simple hardware but limited signal dimensions. Multicarrier waveforms provide flexible spectral control but face PAPR and dynamic-range constraints. Joint waveforms reduce dedicated resource requirements but remain constrained by total optical power. Different schemes should be compared under identical illumination, received optical power, and observation duration.

Sensing algorithms should match the receiver architecture and required outputs. RSS-based trilateration relies on a single PD, whereas AOA and TDOA/PDOA require angle-diversity structures and bandwidth/synchronization support, respectively. Fusion methods improve robustness at the cost of computational and calibration overhead. The choice of observations fundamentally involves a tradeoff between observability and system overhead.

Multiplexing determines the dimension in which communication and sensing resources are separated. FDM and TDM use explicit resource partitioning to simplify receiver separation. CDM uses correlation-domain discrimination to enable time--frequency sharing, while AC/DC multiplexing uses optical-power-domain separation to enable sharing within a waveform. Deeper resource sharing reduces explicit overhead but also increases performance coupling between the two functions.

Multiple access must coordinate communication resource allocation with the distinguishability of sensing observations from multiple users. Orthogonal multiple access offers low interference between users, but with fixed total resources, the resources allocated to each user become constrained as the number of accessing users increases. NOMA improves spectral efficiency but requires joint management of power allocation and sensing thresholds. Position and CSI are both sensing outputs and inputs to multiuser scheduling.

Therefore, directive OW-ISAC should be evaluated beyond data rate or positioning error alone. Under identical operating conditions, evaluation should jointly consider communication performance, sensing accuracy and robustness, and the bandwidth, optical power, hardware, and processing overhead required to achieve both functions.

\section{Reflective OW-ISAC Systems}

Different from directive OW-ISAC systems, reflective systems use reflected light for sensing while supporting communication. In this section, channel modeling, waveform design, sensing algorithms, bidirectional transmission, and multiple access are discussed, followed by a summary and lessons learned.

\begin{figure*}[t!]
\centering
{\includegraphics[width=2\columnwidth]{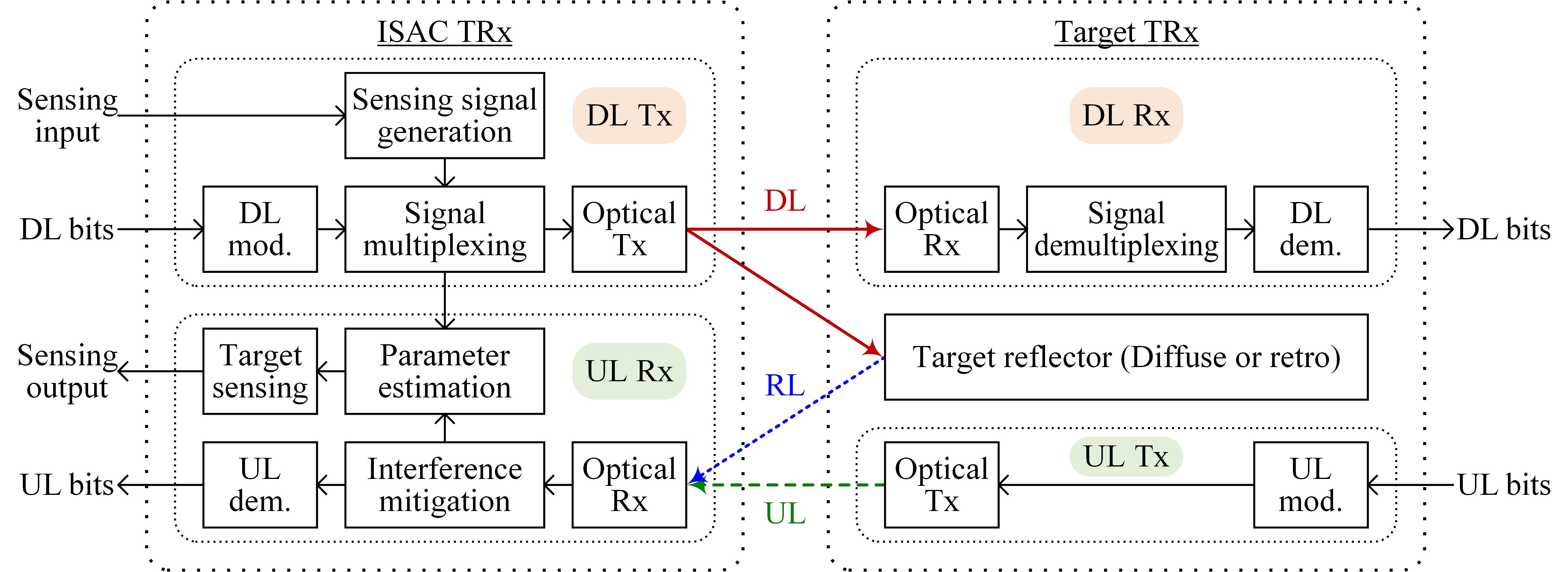}} 
\caption{Schematic diagram of a general reflective OW-ISAC system. mod.: modulation; dem.: demodulation.}
\label{fig:Reflective}
\end{figure*}

Fig.~\ref{fig:Reflective} illustrates the schematic diagram of a general reflective OW-ISAC system, comprising an ISAC TRx and a Target TRx. The ISAC TRx transmits DL communication signals and receives both the reflected signals and the UL signals actively transmitted by the target. The Target TRx receives DL communication signals and transmits UL communication signals, while a target reflector returns part of the DL optical signal. At the ISAC TRx, the sensing input is fed into the sensing signal generation to produce a waveform with known characteristics, such as an m-sequence-based probing signal, for parameter estimation at the target. Meanwhile, the DL bits enter the DL modulation, where symbol mapping and waveform generation produce the DL communication signal. The signal multiplexing combines the communication and sensing signals according to the adopted waveform and resource allocation scheme. The combined signal is then fed into the optical Tx, which performs electrical-to-optical conversion and transmits the resulting optical signal to the target over the DL. Thus, the DL optical signal carries both communication data and information used for sensing. 

At the Target TRx, the optical Rx detects the DL optical signal and performs optical-to-electrical conversion. The resulting electrical signal passes through the signal demultiplexing to extract the DL communication component, after which the DL demodulation recovers and outputs the DL bits. Meanwhile, the DL optical signal illuminates the target reflector, which returns part of the optical signal to the ISAC TRx through diffuse reflection or retroreflection, forming the RL. The reflected signal undergoes two-way propagation from the ISAC TRx to the target and back to the ISAC TRx. Its delay, amplitude, and other characteristics carry information about the target and the propagation path. For UL transmission, the UL bits enter the UL modulation to generate an electrical communication signal. The optical Tx then performs electrical-to-optical conversion and transmits the resulting optical signal to the ISAC TRx over the UL. Both the UL signal and the returned RL signal enter the optical Rx at the ISAC TRx, which supports UL communication reception and reflected-signal reception. The electrical signal from the optical Rx is performed the interference mitigation, which suppresses interference according to the specific signal structure and supplies the corresponding outputs to the UL demodulation and parameter estimation. The UL demodulation recovers and outputs the UL bits, while the parameter estimation uses the reflected signal processed by the interference mitigation and the local reference signal provided by the signal multiplexing to estimate target-related parameters, which are then passed to the target sensing to generate the sensing output.

\subsection{Channel Modeling}

\begin{figure}[t!]
\centering
{\includegraphics[width=1\columnwidth]{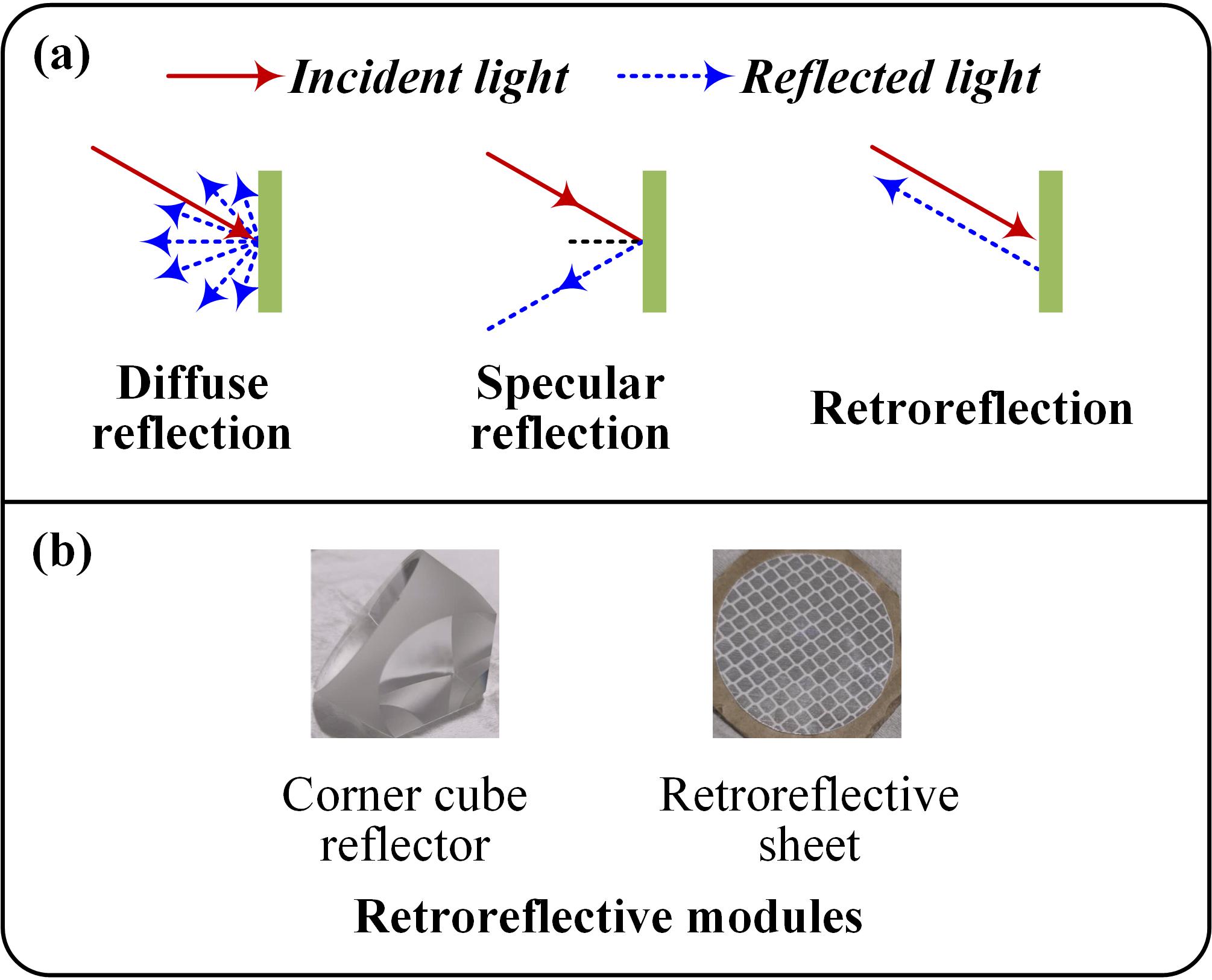}} 
\caption{Illustration of (a) three types of reflections including diffuse reflection, specular reflection and retroreflection, and (b) two types of retroreflective modules including corner cube reflector (CCR) and retroreflective sheet.}
\label{fig:Reflection}
\end{figure}

Fig.~\ref{fig:Reflection}(a) illustrates three types of reflection: diffuse reflection, specular reflection, and retroreflection. The red solid arrows represent incident light, while the blue dotted arrows represent reflected light. Diffuse reflection, specular reflection, and retroreflection differ primarily in the spatial distribution of the reflected light and its propagation direction relative to the incident light. In diffuse reflection, incident light is scattered into multiple directions after illuminating the target. This behavior commonly occurs on rough surfaces, and the reflected energy distribution depends on the surface material, roughness, and illumination geometry. For a receiver located near the transmitter, only part of the scattered light generally enters the receive aperture, potentially resulting in substantial path loss. Consequently, the received return power depends on the angular distribution of the reflected light and the receiver geometry. The multiple blue arrows indicate different scattering directions, in which the reflected intensities are not necessarily equal. In specular reflection, light propagates predominantly in the direction determined by the law of reflection: the angle of reflection equals the angle of incidence, with the surface normal indicated by the black dashed line. Compared with diffuse reflection, the reflected optical energy is concentrated, but its direction depends on the incident direction and surface orientation. For colocated or closely spaced transmitters and receivers, reflected light can be efficiently collected only under suitable geometric conditions. Spatially separating the transmitter and receiver allows reception of specularly reflected light under specific geometric conditions, but increases layout and alignment requirements and may hinder compact integration. In retroreflection, reflected light is directed predominantly back toward the source over a range of incidence angles, rather than scattered in multiple directions as in diffuse reflection. Compared with specular reflection, retroreflection reduces the dependence of the return link on precise reflector orientation. These properties make retroreflectors suitable for reflective OW-ISAC systems with colocated or closely spaced transmitters and receivers. Fig.~\ref{fig:Reflection}(b) shows two types retroreflective modules: a CCR and a retroreflective sheet. Xiong et al.~\cite{xiong2026retroreflective} demonstrated a hybrid tag that uses two colocated CCRs, one for ranging and the other for simultaneous uplink communication via a liquid-crystal shutter.

Reflection-based channel models should be selected according to the reflecting surface and system geometry. Zhang et al. developed an integrated model for NLOS visible light channels formed by reflections from the ground and objects, relating environmental changes to both sensing observations and communication performance \cite{zhang2024channel}. For retroreflective VLCP, Shao et al. generalized the return-channel model to account for arbitrary relative sizes of the PD and CCR and validated it using a dedicated ray-tracing simulator \cite{shao2023r}. These studies address different reflection mechanisms and geometric assumptions. For the CCR-based architecture considered here, channel modeling focuses on the retroreflective sensing path: the DL light emitted by the TRx illuminates a retroreflector mounted on the target, which returns part of the optical energy along approximately the same path to form a round-trip sensing link. Its effective gain depends on the optical power distribution and divergence of the source, propagation distance, the reflectance and angular acceptance range of the retroreflector, and the aperture, orientation, and FOV of the receiver. A tractable model capturing these factors facilitates received signal strength evaluation, link budget analysis, and parameter optimization. Retroreflective sensing channel models have been developed for point-source and area-source retroreflections, represented by a narrow-beam LD and a wide-beam LED panel, respectively, to characterize the return-link gain under different emission characteristics and optical coupling conditions \cite{cui2024retroreflective}. These retroreflections are illustrated in Fig.~\ref{fig:Model}.

\subsubsection{Point Source Retroreflection Model}

\begin{figure}[t!]
\centering
{\includegraphics[width=1\columnwidth]{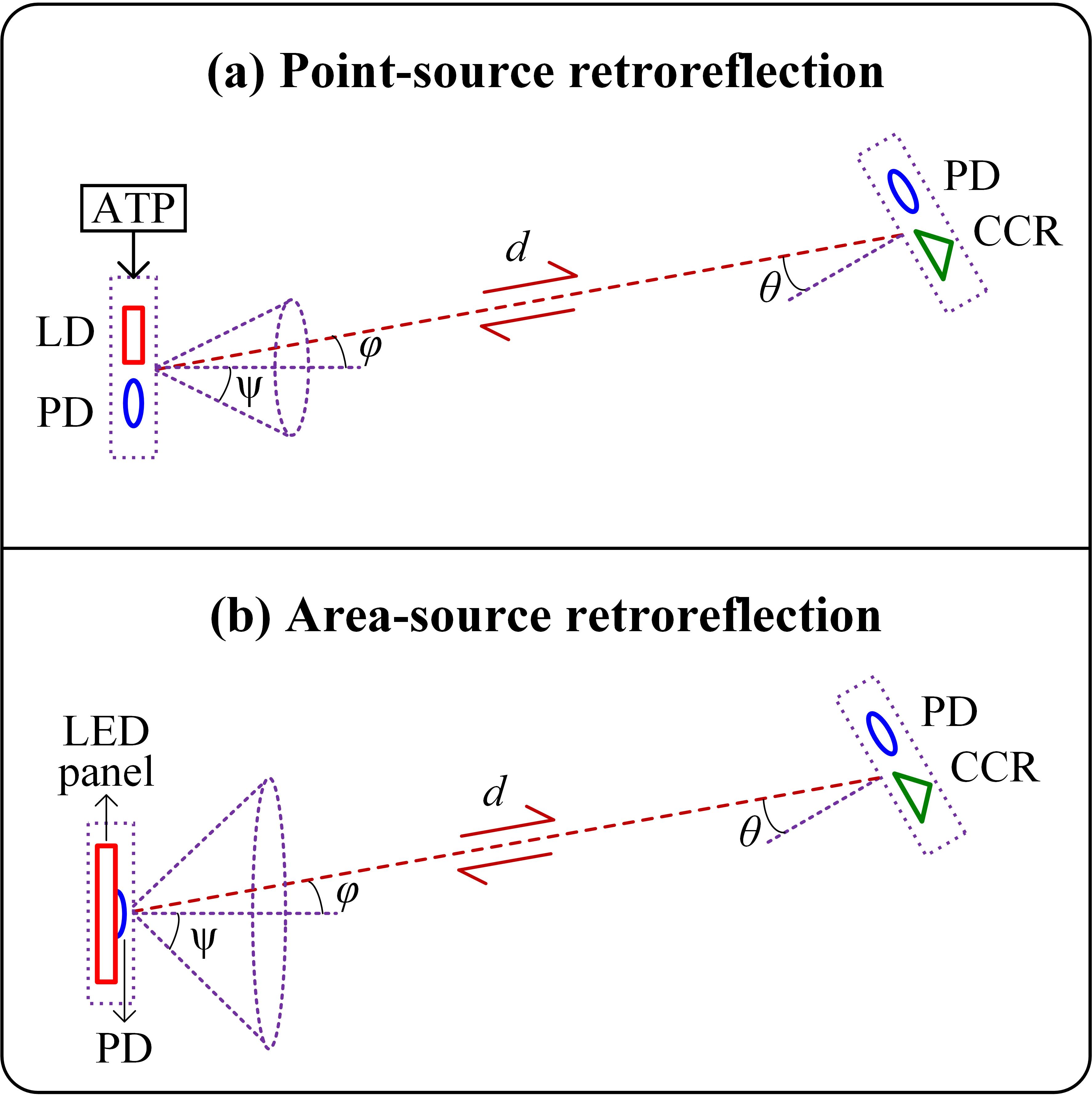}} 
\caption{Illustration of two types of retroreflection channel models: (a) point-source retroreflection and (b) area-source retroreflection.}
\label{fig:Model}
\end{figure}

As shown in Fig.~\ref{fig:Model}(a), the point-source retroreflection employs a narrow-beam LD, with an acquisition, tracking, and pointing (ATP) module assisting beam alignment with the target. The target PD receives the direct optical signal for DL communication, while the CCR returns the incident light to the PD near the transmitter for sensing. Under ATP-assisted alignment and the assumption that the beam is fully intercepted by the CCR, the point-source model characterizes the retroreflective channel gain in terms of the source emission characteristics, propagation distance, CCR reflection characteristics, and reception conditions. The channel gain is expressed as \cite{cui2024retroreflective}
\begin{equation}
h_{\mathrm{s}}^{\mathrm{point}}
=
\left\{
\begin{array}{l}
\displaystyle
\frac{(m_{\mathrm{p}}+1)A_{\mathrm{s}}\rho_{\mathrm{s}}k}
{8\pi d^{2}}
\cos^{m_{\mathrm{p}}+1}(\varphi)\kappa(\varphi)\cos(\theta),
\\[4pt]
\text{for } 0\leq\theta\leq\Phi_{\mathrm{r}}
\text{ and } 0\leq\varphi\leq\Phi_{\mathrm{s}},
\\[4pt]
0,\quad \text{otherwise}.
\end{array}
\right.
\label{eq:point_source_channel}
\end{equation}
where $m_{\mathrm{p}}$ denotes the Lambertian emission order of the point source, and $d$ is the one-way distance between the transceiver and the target. $A_{\mathrm{s}}$ and $\rho_{\mathrm{s}}$ are the active area and responsivity of the sensing PD, respectively, while $k$ denotes the CCR reflectance. The angles $\varphi$ and $\theta$ denote the source irradiance angle and the CCR incidence angle, respectively. $\Phi_{\mathrm{r}}$ and $\Phi_{\mathrm{s}}$ are the acceptance half-angle of the CCR and the half-angle FOV of the sensing PD, respectively. The factor $\kappa(\varphi)$ represents the optical system gain on the transceiver side. 

\subsubsection{Area Source Retroreflection Model}

As shown in Fig.~\ref{fig:Model}(b), the area-source retroreflection employs a wide-beam LED panel to illuminate a broader region and operates without ATP-assisted alignment. The target PD receives the DL communication signal, while the CCR returns part of the incident light to the PD near the transmitter. Owing to the orientation and finite angular acceptance range of the CCR, not all light emitted by the source contributes to an effective return. Therefore, in addition to the distance- and angle-dependent terms, the area-source model introduces an effective reflecting ratio $\xi(\varphi,\theta)$ to account for the effects of the source area, CCR geometry, and receiver layout on the return-link gain. The channel gain is expressed as \cite{cui2024retroreflective}
\begin{equation}
h_{\mathrm{s}}^{\mathrm{area}}
=
\left\{
\begin{array}{l}
\displaystyle
\frac{(m_{\mathrm{a}}+1)A_{\mathrm{s}}\rho_{\mathrm{s}}k}
{8\pi d^{2}}
\cos^{m_{\mathrm{a}}+1}(\varphi)\kappa(\varphi)\cos(\theta)
\xi(\varphi,\theta),
\\[4pt]
\text{for } 0\leq\theta\leq\Phi_{\mathrm{r}}
\text{ and } 0\leq\varphi\leq\Phi_{\mathrm{s}},
\\[4pt]
0,\quad \text{otherwise}.
\end{array}
\right.
\label{eq:area_source_channel}
\end{equation}
where $m_{\mathrm{a}}$ denote the Lambertian emission order of area source.

Regarding applications, the point-source retroreflection concentrates the transmitted optical power into a narrow beam and is suitable for long-range directional communication and sensing where ATP can maintain alignment. The area-source retroreflection provides broader illumination using a wide beam and is suitable for short-range communication and sensing over a coverage area, such as target ranging within the coverage of an indoor LED panel. The two retroreflections emphasize transmission range and coverage, respectively, and should be selected according to the alignment conditions and coverage requirements.

\subsection{Waveform Design}

\begin{figure}[t!]
\centering
{\includegraphics[width=0.7\columnwidth]{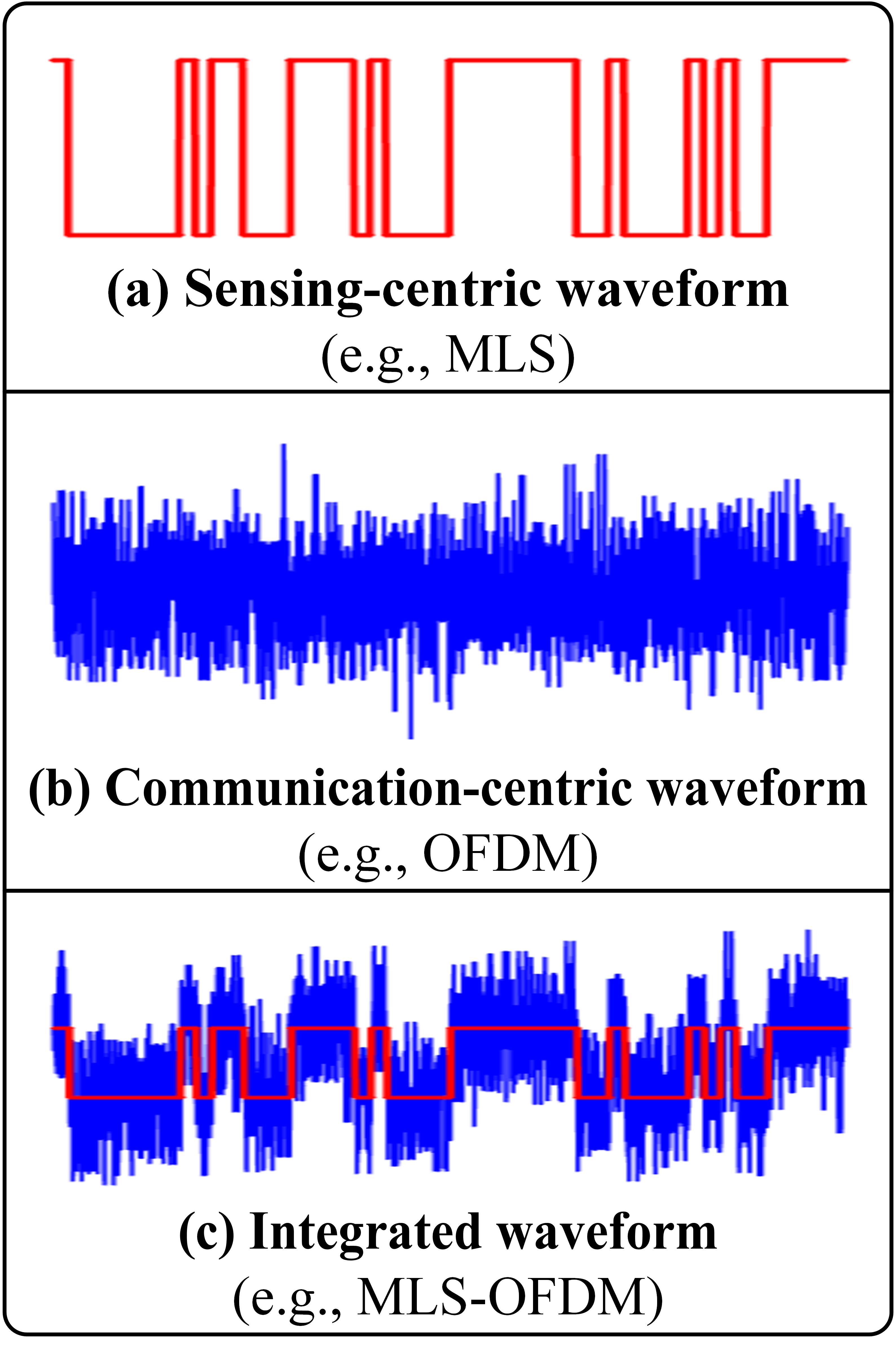}} 
\caption{Illustration of three types of waveforms: (a) sensing-centric waveform, (b) communication-centric waveform, and (c) integrated waveform.}
\label{fig:Waveform}
\end{figure}

Early optical waveform integration includes a unified design combining quadrature phase-shift keying (QPSK) and direct-sequence spread spectrum (DSSS) \cite{cao2022unified}. This approach illustrates the use of a communication modulation format together with a known spreading structure, rather than assigning entirely separate transmissions to the two functions. In reflective OW-ISAC systems, the transmitted waveform carries DL communication data while providing a probing signal for target sensing. The target receiver recovers communication data from the directly received optical signal, whereas the ISAC TRx performs sensing using the reflected signal and locally available transmit reference information. Therefore, waveform design needs to balance data transmission efficiency, correlation properties, and practical optoelectronic constraints. According to their design priorities, representative waveforms can be classified into sensing-centric, communication-centric, and integrated waveforms, as illustrated in Fig.~\ref{fig:Waveform}. 

\subsubsection{Sensing-Centric Waveforms}

As shown in Fig.~\ref{fig:Waveform}(a), sensing-centric waveforms are primarily designed for target detection and delay estimation, typically employing sequences with known structures and favorable autocorrelation properties. A representative example is the maximum length sequence (MLS), also known as an m-sequence. Its favorable autocorrelation produces a pronounced peak at the correct delay, facilitating propagation delay estimation from noisy returns. Key parameters in sensing-centric waveform design include the sequence length, chip rate, and repetition period. The chip duration and effective modulation bandwidth affect the width of the correlation mainlobe, while the sequence length and observation duration influence the accumulated echo energy and the sensing update rate. A fixed MLS primarily provides a known probing structure and does not inherently carry arbitrary user data. To support simultaneous information transmission, communication bits can be embedded through sequence selection or code index modulation. For example, existing studies have incorporated code index modulation into MLS generation, enabling the sensing sequence to convey additional information bits \cite{wang2026multiuser}. Pulse-based designs provide another way to retain a known sensing structure while conveying data. Wen et al. investigated pulse sequence sensing combined with PPM (PSS-PPM) for optical ISAC \cite{wen2023pulse}. The pulse-sequence structure supports delay estimation, while pulse-position choices carry communication information. Tian et al. subsequently investigated a Gaussian pulse-based PSS-PPM scheme and evaluated communication and ranging in single-user and multi-user scenarios under atmospheric turbulence \cite{tian2025gaussian}. These designs connect sensing-sequence construction with communication mapping and pulse shaping.

\subsubsection{Communication-Centric Waveforms}

As shown in Fig.~\ref{fig:Waveform}(b), Communication-centric waveforms prioritize data transmission while reusing communication signals for sensing. OFDM is a representative example. Although the communication data carried by OFDM vary over time, the transmitted symbols are known at the ISAC TRx. Therefore, known data symbols or pilots can serve as sensing references for processing the reflected signal, without requiring an additional dedicated sensing sequence. OFDM has been investigated for joint optical wireless communication and localization \cite{muller2022joint}, and subsequently for communication and ranging over a retroreflective optical link \cite{cui2024retroreflective}. The parameters of communication-centric waveforms are generally selected according to communication requirements, and their correlation properties are not necessarily optimized for sensing. Moreover, the high PAPR of OFDM may cause the signal to exceed the usable dynamic range of an LED or LD. Although clipping limits signal peaks, it also introduces distortion and alters the waveform correlation properties. Therefore, the transmit signal amplitude, DC bias, and clipping level need to be coordinated according to the device dynamic range. Communication-waveform reuse is not restricted to OFDM. PAM waveform design has also been investigated for joint visible light communication and sensing \cite{wang2024pam}. In multicarrier systems, Wen et al. developed performance metrics and joint resource allocation for DCO-OFDM, explicitly accounting for colored clipping noise and optimizing the DC bias and subcarrier powers \cite{wen2024free}. Layered asymmetrically clipped optical OFDM (LACO-OFDM) has likewise been studied as an optical ISAC waveform \cite{li2026laco}. These alternatives motivate evaluating the transmitted optical waveform after biasing and clipping, rather than assessing only the underlying bipolar electrical signal. The sensing properties of optical OFDM also depend on the constraints used to construct it. Nikolaidou et al. analyzed the ambiguity function (AF) of DCO-OFDM and showed how DC bias, Hermitian symmetry, and the fourth-order moment of the signal constellation influence its statistics \cite{nikolaidou2026performance}. Consequently, sensing results for conventional RF OFDM cannot be transferred directly to optical OFDM without accounting for these differences.

\subsubsection{Integrated Waveform}

As shown in Fig.~\ref{fig:Waveform}(c), integrated waveforms combine a structured sensing sequence with a communication waveform, allowing the two functions to be balanced through adjustable resource allocation. Taking MLS-OFDM as an example, the red stepped waveform represents the MLS component, while the blue fluctuations represent the OFDM component. The two components are superimposed in the electrical domain. Their relative power allocation provides a way to balance communication and sensing. Under a fixed transmit resource budget, increasing the MLS contribution emphasizes the known sensing sequence, while increasing the OFDM contribution favors communication data recovery. The average emitted optical power also depends on DC bias and clipping, so it should be distinguished from the electrical power allocated to the two components. The waveform parameters should therefore be selected according to communication bit error rate (BER) requirements, sensing error requirements, and actual link conditions. Du et al. proposed an OFDM-embedded MLS waveform that supports this flexible design approach \cite{du2025flexible}. Integration can also be performed through the structure and allocation of multicarrier resources. Adaptive resource allocation has been investigated for asymmetrically clipped DC-biased optical OFDM (ADO-OFDM) \cite{wen2024adaptive}, while enhanced ADO-OFDM (EADO-OFDM) provides a further framework for flexible waveform design and resource allocation \cite{wen2025optical}. Another approach combines DCO-OFDM with an additional null-space sensing signal \cite{zhang2026waveform}. These schemes extend the design variables beyond the power ratio of two superimposed signals to include the allocation of components, subcarriers, and sensing-signal dimensions. Chirp-based integration combines a frequency-swept probing structure with communication modulation. Examples include linear frequency modulation with continuous phase modulation (LFM-CPM) \cite{wen2023free} and orthogonal chirp division multiplexing (OCDM)-based FMCW waveform design \cite{ban2025ocdm}. A centralized microwave-photonic OCDM-IM-FMCW architecture has also been investigated for FSO-ISAC \cite{ban2026centralised}. These approaches require their own modulation and receiver models; a frequency-swept electrical modulation waveform should be distinguished from a swept optical carrier detected coherently. Spatial control provides an additional design dimension. Li et al. combined a Si-SiN dual-layer optical phased array (OPA) with dual-pulse interval modulation to support beam steering, data transmission, and ToF-based ranging \cite{li2024integrated}. OPA-based performance metrics and beamforming optimization were investigated in \cite{wen2025optical2}, followed by joint OPA beamforming and OFDM waveform optimization with separate communication and sensing subcarriers \cite{wen2026joint}. These studies connect temporal and spectral waveform design with the spatial distribution of transmitted optical power. In addition, the design must also reflect the propagation environment. AquaSaC extends unified optical waveform design to underwater sensing and communication and includes adaptive waveform optimization for underwater operation \cite{zhang2026aquasac}. Its application illustrates why waveform parameters and processing assumptions should be reconsidered when moving from indoor or atmospheric links to underwater channels.

Waveform design must satisfy the real-valued and nonnegative requirements of IM/DD, along with optical power and bandwidth constraints. Different waveforms should be compared with comparable resource configurations and observation durations to distinguish the effects of waveform structure from those of resource allocation.

\subsection{Sensing Algorithms}

In reflective OW-ISAC systems, sensing algorithms extract target parameters, such as range, from the returned optical signal. This subsection introduces two representative approaches: ToF-based time-domain delay estimation and FMCW-based beat frequency estimation. Both exploit the round-trip propagation delay to obtain range information, but ToF estimates the delay directly, whereas FMCW maps it to a beat frequency through frequency sweeping.

\subsubsection{ToF}

The ToF method determines target range by estimating the time difference between a transmitted signal and its reflection. For short pulses, the delay can be estimated from the echo arrival time. For MLS, OFDM, and their integrated waveforms, the known local transmit signal can serve as a reference for cross-correlation-based delay estimation. Therefore, ToF sensing is applicable to continuously modulated signals as well as isolated optical pulses. The ToF method can reuse known communication waveforms for delay estimation. Its ranging performance depends on the effective signal bandwidth, echo signal to noise ratio (SNR), observation duration, waveform correlation properties, as well as synchronization and system calibration errors. In the presence of multiple targets or multipath propagation, the correlation output may exhibit multiple peaks, and the strongest peak does not necessarily correspond to the target of interest. The desired return should therefore be identified using range search constraints, peak detection, and target association. If a strong echo masks a weaker one, the strong echo component can be estimated and subtracted to improve weak-target detectability. Interference-mitigation-assisted joint ranging has been demonstrated in multiuser retroreflective optical ISAC (RO-ISAC) systems \cite{wang2026multiuser}. Range estimation can be incorporated into a wider positioning system when sufficient geometric information is available. RO-ISAC has been investigated for indoor three-dimensional positioning \cite{wang2024retroreflective}, and a unmanned aerial vehicle (UAV)-aided architecture employing angle-diversity transmitters extends the application to airborne platforms \cite{wang2025uav}. These examples add geometric and coverage requirements to waveform processing: a single range measurement alone does not uniquely determine an unconstrained three-dimensional position.

\subsubsection{FMCW}

The FMCW method converts the round-trip propagation delay into a measurable beat frequency through linear frequency sweeping. In reflective OW-ISAC systems employing optical carrier frequency sweeping, the reflected optical field is coherently mixed with a local optical reference. Photodetection produces a beat signal containing range and Doppler information, from which target parameters are extracted through digital signal processing (DSP). For a stationary target and a calibrated linear sweep, the beat frequency increases with the round-trip propagation delay. The receiver estimates this frequency and uses the known sweep rate to recover the target distance, provided that the echo and reference lie within the same valid linear chirp segment. A wider effective sweep bandwidth improves the separation of closely spaced targets. Practical resolvability also depends on the observation window, spectral leakage, and differences in return strength. Zero-padding or spectral peak interpolation can refine the frequency estimation grid but does not increase the actual sweep bandwidth. For schemes carrying communication data through optical intensity modulation, the communication envelope modulates the beat signal amplitude. Envelope estimation and normalization can therefore be employed to recover the beat signal. However, normalization may amplify noise when the envelope amplitude is small, requiring coordination between communication modulation and sensing processing \cite{wen2026achievable}. FMCW sensing converts delay measurement into frequency estimation and can support joint range and velocity sensing through joint processing of multiple chirp segments. Its performance depends on sweep linearity, frequency calibration, laser phase noise, and received SNR. Furthermore, amplitude or phase variations introduced by communication modulation may perturb beat signal extraction. Therefore, algorithm design should coordinate sweep calibration, compensation for communication modulation, and target parameter estimation according to the specific modulation scheme. Recent work further links communication encoding to sensing-receiver design. Chen et al. proposed a reduced-BPSK (RBPSK)-FMCW waveform to mitigate the impact of communication phase modulation on the beat signal, together with a segmented pilot strategy and a silicon-photonic OPA \cite{chen2026optical}. Pang et al. investigated frequency-modulated waveform encoding with a MIMO architecture, using OPA transmission and a PD array for directional sensing \cite{pang2026optical}. The former addresses modulation-induced disturbances in beat extraction, while the latter incorporates spatial processing into target discrimination.

\subsection{Bidirectional Transmission}

\begin{figure}[t!]
\centering
{\includegraphics[width=1\columnwidth]{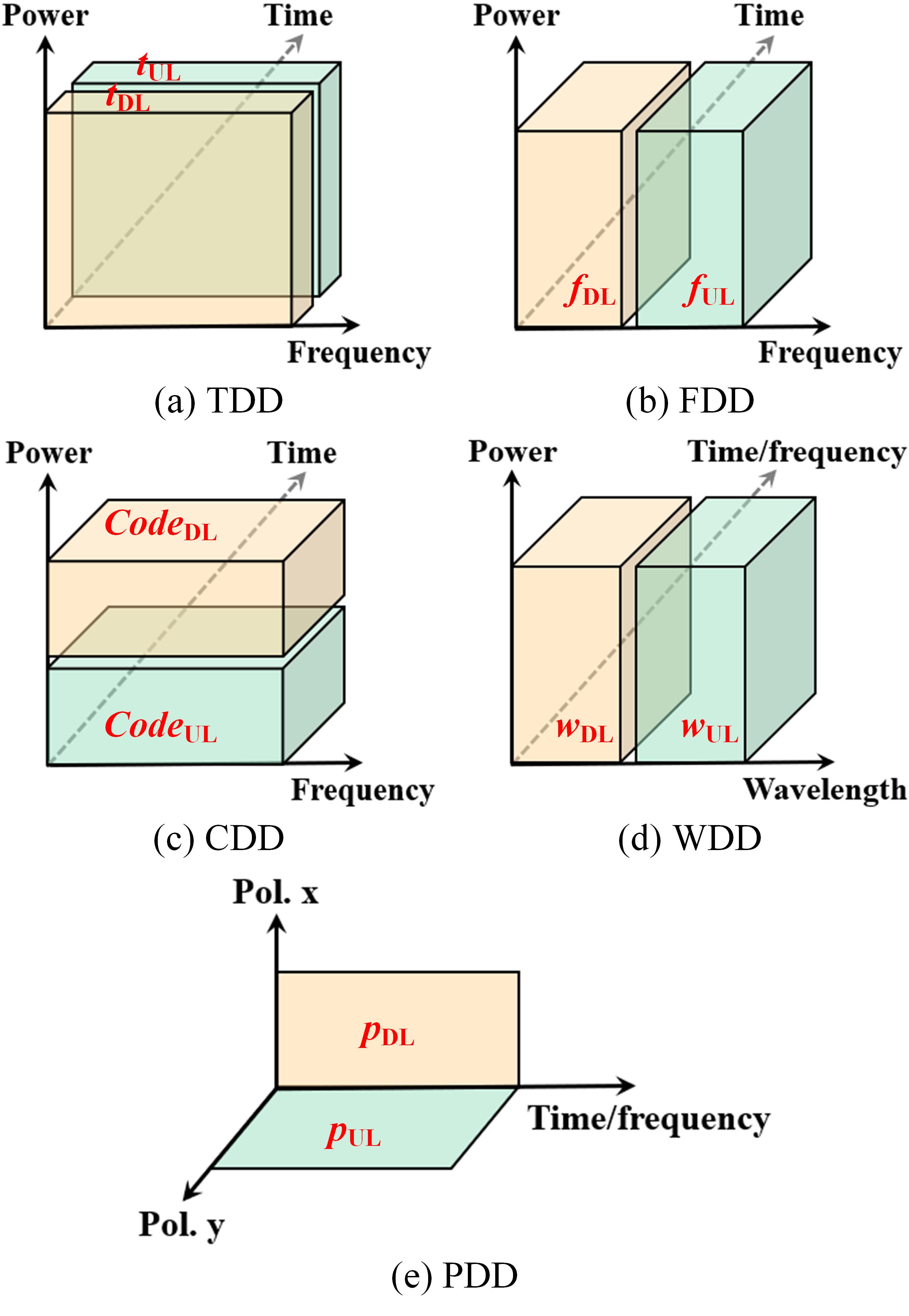}} 
\caption{Illustration of five types of bidirectional transmission schemes: (a) TDD, (b) FDD, (c) CDD, (d) WDD, and (e) PDD.}
\label{fig:Bidirection}
\end{figure}

In reflective OW-ISAC systems, the DL signal delivers data to the target while providing illumination for reflection-based sensing, whereas the UL signal carries data from the target. When an independent UL light source is deployed at the target, the UL signal and the reflected DL signal may be superimposed at the ISAC TRx, affecting both UL demodulation and sensing parameter estimation. Therefore, bidirectional transmission should support DL and UL communication while ensuring effective extraction of the sensing echoes. This subsection introduces five bidirectional transmission schemes: time-division duplexing (TDD), frequency-division duplexing (FDD), code-division duplexing (CDD), wavelength-division duplexing (WDD), and polarization-division duplexing (PDD), which separate DL and UL signals in the time, frequency, code, wavelength, and polarization domains, respectively, as shown in Fig.~\ref{fig:Bidirection}.

\subsubsection{TDD}

As shown in Fig.~\ref{fig:Bidirection}(a), TDD allocates DL and UL communication to different time intervals, reusing the same spectrum in separate time slots to enable half-duplex bidirectional communication. The two colored blocks are separated along the time axis but span the same range along the frequency axis, indicating that the DL and UL reuse the same frequency band in different time slots. The power axis illustrates the signal power in each slot. The equal illustrative heights do not imply that the DL and UL transmit powers must be identical, and the actual power levels can be configured separately according to the respective link conditions and performance requirements. Coordinating transmission times, reception windows, and guard intervals (GIs) can reduce temporal overlap between the UL signal and the reflected DL signal, thereby mitigating their mutual interference. The main advantages of TDD are straightforward resource allocation and reduced reliance on wavelength- and polarization-selective components. However, alternating DL and UL transmission introduces waiting time, and the effective data rate and sensing update rate depend on the slot configuration and guard overhead. GIs should be determined according to propagation delays, frame structure, and hardware switching times. Moreover, TDD operation for DL and UL communication does not preclude echo reception during the DL phase, and appropriate transmit-receive isolation is still required at the ISAC TRx. Previous work has demonstrated bidirectional RO-ISAC using TDD and clipped OFDM and compared the performance of fixed and adaptive GIs \cite{wang2025bidirectional}. Adaptive configuration based on ranging can reduce the redundant overhead of fixed guard intervals while retaining a margin for ranging errors, thereby improving time utilization.

\subsubsection{FDD}

As shown in Fig.~\ref{fig:Bidirection}(b), FDD assigns different signal frequency bands to the DL and UL, enabling simultaneous transmission. In the absence of additional modulation or frequency conversion along the reflection path, the reflected DL generally remains within the frequency band of the DL signal. FDD reduces spectral overlap between the DL and UL, but the bandwidth allocated to each direction is constrained by the effective modulation bandwidth of the devices. The effective bandwidth allocated to the DL also affects sensing performance. A representative implementation is subband division duplexing (SDD) based on $m$-CAP, which allocates different subbands to the DL and UL \cite{Nie2026Bidirectional}. In this scheme, the UL signal and the reflected DL signal are detected by the same PD and may be superimposed asynchronously because of the difference between their one-way and round-trip propagation delays. Matched filtering supports UL data recovery, but the UL component may still interfere with ranging when the mixed received signal is directly cross-correlated with the local DL reference. The scheme therefore reconstructs the UL signal using the recovered UL data and subtracts its estimated signal from the mixed received signal before cross-correlation, thereby improving echo extraction and ranging performance. 

\subsubsection{CDD}

As shown in Fig.~\ref{fig:Bidirection}(c), CDD assigns different code sequences to the DL and UL, allowing both directions to transmit over the same time and frequency resources while distinguishing the signals through code-domain processing. The labels ${Code}_{\mathrm{DL}}$ and $Code_{\mathrm{UL}}$ denote the code sequences used for the DL and UL, respectively. After code synchronization, the receiver uses the corresponding local code for despreading or correlation detection, enhancing the desired signal through correlation accumulation while suppressing other signal components through the low cross-correlation between different codes. In reflective OW-ISAC, if the reflector introduces no additional coding, the reflected DL signal generally retains the coding structure of the transmitted DL signal, whereas the active UL signal from the target uses a different code sequence. The ISAC TRx can therefore recover UL data using the UL code and perform correlation processing and delay estimation on the reflected signal using the locally known DL transmit waveform as a reference. Code design should account for both communication and sensing requirements: low cross-correlation between the DL and UL codes helps mitigate mutual interference, while favorable autocorrelation properties of the coded DL waveform facilitate echo detection and delay estimation. A CDD-based bidirectional transmission scheme has been proposed specifically for MLS-assisted RO-ISAC \cite{du2026bidirectional}. It brings the code-domain separation principle into a system that uses the MLS for sensing, supporting the joint consideration of duplexing codes and the sensing reference rather than treating them as independent design choices.

The separation performance of CDD depends on the correlation properties of the code sequences under practical reception conditions. Sequences that are orthogonal at zero relative delay may not remain orthogonal in the presence of propagation delays, synchronization errors, or multipath. Cross-correlation should therefore be evaluated over the expected delay range, rather than assessing isolation solely under ideal synchronization. When the UL signal and the reflected echo differ substantially in received power, residual correlation components from a strong signal may mask weak echoes, requiring power control or interference mitigation to improve reception. CDD enables signal separation while sharing time and frequency resources, but still incurs resource overhead. In conventional direct-sequence spread-spectrum implementations, the sequence length and chip rate should be selected according to the communication rate, synchronization complexity, and device bandwidth. For IM/DD systems, the actual transmitted coded waveform must also satisfy the real-valued and nonnegative requirements while maintaining suitable correlation properties under the effects of biasing, clipping, and device nonlinearity.

\subsubsection{WDD}

As shown in Fig.~\ref{fig:Bidirection}(d), WDD assigns different optical carrier wavelengths to the DL and UL, enabling simultaneous transmission and reuse of the same frequency band. The two colored blocks are separated along the wavelength axis, indicating wavelength-based separation of the DL and UL, while their occupied regions may overlap in time and frequency. The power axis illustrates signal power, and the actual DL and UL transmit powers can be configured independently according to their respective link conditions and performance requirements. In reflective OW-ISAC systems, the DL optical signal delivers data to the target and provides illumination for reflective sensing. Without wavelength conversion along the reflection path, the reflected DL signal generally remains within the receive passband associated with the DL wavelength, while the target transmits UL data using an independent optical source at another wavelength. The optical signal received at the ISAC TRx therefore contains UL communication and reflected DL components at different wavelengths. A wavelength demultiplexer or optical filters can separate these components into their respective receive branches before PD. The UL branch performs synchronization and data demodulation, while the sensing branch correlates the reflected signal with the locally known DL waveform to estimate the propagation delay. A key advantage of WDD is wavelength selection before PD, which suppresses the UL signal entering the sensing branch and the reflected DL signal entering the UL branch. This reduces mutual interference and eases the dynamic-range requirements of the receiver front end. A previous study employed blue light for the DL and green light for the UL, together with corresponding optical filters to extract the reflected and UL communication signals, demonstrating the feasibility of WDD-based full-duplex bidirectional retroreflective optical ISAC \cite{chen2025full}.

\subsubsection{PDD}

As shown in Fig.~\ref{fig:Bidirection}(e), PDD assigns mutually orthogonal polarization states to the DL and UL, enabling simultaneous transmission within the same frequency band and at the same optical carrier wavelength. The signals are separated through polarization selection. The labels $p_{\mathrm{DL}}$ and $p_{\mathrm{UL}}$ denote the DL and UL polarization states, respectively, while Pol. x and Pol. y represent two orthogonal linear polarization directions. The two colored blocks occupy different polarization dimensions but may overlap in time and frequency, illustrating the use of polarization to distinguish the DL and UL. In reflective OW-ISAC systems, the DL light can be linearly polarized along the x direction, while the UL light actively transmitted by the target is polarized along the y direction. When the reflected signal preserves the DL polarization state, the ISAC TRx can separate the two optical components using a polarization beam splitter before PD. Polarization preservation along the reflection path is an important implementation condition for PDD. However, its separation performance depends on the received polarization states and the isolation provided by the polarization-selective components. Changes in target orientation, misalignment between the transmit and receive polarization axes, and reflection-induced polarization changes may degrade isolation. A finite extinction ratio also allows unwanted components to enter the receive branches. Practical systems should therefore account for losses introduced by polarization optics, received power differences, and polarization alignment, and may incorporate polarization tracking and control to maintain effective separation. A conventional CCR may alter the incident polarization state, causing the reflected DL signal to lose orthogonality with the UL signal and introducing inter-polarization crosstalk. Therefore, the transmit and receive polarization configurations should account for the polarization response of the reflector. A previous study employed a polarization-maintaining CCR (PM-CCR) to reduce reflection-induced polarization changes and used orthogonal polarization analyzers to extract the reflected and UL signals separately, experimentally demonstrating the feasibility of PDD-based bidirectional retroreflective optical ISAC \cite{he2026bidirectional}.

\subsection{Multiple Access}

In reflective OW-ISAC systems, multiple access allocates communication resources among users to support multiuser data transmission in conjunction with multi-target sensing. DL access requires mapping each user data to the corresponding resources so that users can recover their own information. In architectures supporting active UL transmission, signals transmitted by different users must also be distinguished. Meanwhile, the ISAC TRx may receive superimposed echoes from multiple targets. Hence, multiple-access design should consider the relationship between communication resource allocation and multi-target echo processing.

In CCR-based reflective OW-ISAC systems, communication resource allocation specifies which data each user receives and demodulates, but does not automatically assign user identifiers to the reflected echoes. For example, when data for different users are mapped to different subcarriers and all targets are illuminated by the same optical signal containing these subcarriers, each CCR generally returns the composite waveform it receives, rather than selectively reflecting only the subcarriers allocated to its associated user. Therefore, even when users can recover their own data separately, the ISAC TRx must still process superimposed echoes from multiple targets. The receiver can distinguish echoes based on propagation delay or direction of arrival, or through separate spatial receive branches. It can then associate these echoes with users based on known user positions, tracking histories, or auxiliary identity information. A previous study proposed a hybrid access scheme based on the OFDM-MLS-CIM waveform, combining OFDMA and index modulation multiple access (IMMA) \cite{wang2026multiuser}. The OFDM component carries data on subcarriers, while the MLS component conveys code index bits through sequence selection. OFDM bits and code index bits can be allocated to users according to their channel conditions and data rate requirements. For example, OFDM bits may be assigned to a near user and code index bits to a far user. Alternatively, both types of bits may be allocated to the same user. Experiments involving two users demonstrated the feasibility of supporting multiuser DL communication and reflective ranging using this scheme.

For bidirectional multiuser transmission, another study combined WDD with inter-user subcarrier allocation to implement a multiuser full-duplex RO-ISAC system \cite{chen2025experimental}. Different optical wavelengths distinguish UL communication signals from reflected DL signals. OFDMA assigns different subcarrier sets to users in the DL, while DFT-spread OFDM is employed in the UL with different subcarrier blocks allocated to different users. Thus, wavelength division provides DL-UL separation, whereas subcarrier allocation distributes communication resources among users. Interference mitigation is further applied to the superimposed echoes from multiple targets for ranging. NOMA provides a further option for sharing optical OFDM resources. Luong et al. analyzed NOMA-assisted optical OFDM ISAC with clipping distortion \cite{luong2026performance}. This introduces an additional interaction between user multiplexing and waveform nonlinearity, so power allocation and interference cancellation should be assessed together with the clipping process. SDMA can instead exploit spatially directed links. Xiong et al. investigated hybrid modulated retro-reflector (MRR)-assisted long-range SDMA for industrial IoT applications \cite{xiong2026hybrid}. Their hybrid arrangement uses unmodulated retroreflectors for ranging and modulated returns to convey identification information. This represents a different UL architecture from the independent active optical transmitters considered above: the return carries information through target-side modulation of incident light. It therefore requires joint consideration of spatial separation, target identification, and return-signal processing.

Multiuser access must also account for link disparities and near-far effects. Stronger echoes may mask weaker ones, and the interference mitigation methods discussed earlier can improve weak-target detection, although their effectiveness depends on the accuracy of channel and delay estimation. Under device bandwidth, transmit power, and receiver dynamic-range constraints, practical resource allocation should jointly consider the data rate, BER, ranging error, and sensing update requirements of each user, balancing overall system efficiency and user fairness.

\subsection{Summary and Lessons Learned}

\begin{table*}[!t]
\centering
\caption{Representative Reflective OW-ISAC Systems}
\renewcommand{\arraystretch}{1.5}
\begin{tabular}{ccccccccc}
\hline
Reference & Year & Reflection & Waveform & Sensing algorithm & Sensing output & Transmission & Multiple access & Evaluation \\ 
\hline
\cite{cao2022unified} & 2022 & Diffuse & QPSK-DSSS & TOF & Distance & Simplex & - & Simulation\\
\hline
\cite{muller2022joint} & 2022 & Retro & DCO-OFDM & TOF & Distance & Simplex & - & Experiment\\
\hline
\cite{wen2023pulse} & 2023 & Retro & PSS-PPM & TOF & Distance & Simplex & - & Simulation\\
\hline
\cite{wen2023free} & 2023 & Retro & LFM-CPM & TOF & Distance & Simplex & - & Simulation\\
\hline
\cite{wen2024free} & 2024 & Retro & DCO-OFDM & TOF & Distance & Simplex & - & Simulation\\
\hline
\cite{wen2024adaptive} & 2024 & Retro & ADO-OFDM & TOF & Distance & Simplex & - & Simulation\\
\hline
\cite{cui2024retroreflective} & 2024 & Retro & DCO-OFDM & TOF & Distance & Simplex & - & Experiment\\
\hline
\cite{wang2024retroreflective} & 2024 & Retro & DCO-OFDM & TOF & 3D position & Simplex & - & Simulation\\
\hline
\cite{li2024integrated} & 2024 & Diffuse & DPIM & TOF & Distance & Simplex & SDMA & Experiment\\
\hline
\cite{tian2025gaussian} & 2025 & Retro & Gaussian PSS-PPM & TOF & Distance & Simplex & - & Simulation\\
\hline
\cite{ban2025ocdm} & 2025 & Diffuse & OCDM-FMCW & FMCW & Distance & Simplex & - & Experiment\\
\hline
\cite{wen2025optical} & 2025 & Retro & EADO-OFDM & TOF & Distance & Simplex & - & Simulation\\
\hline
\cite{wen2025optical2} & 2025 & Diffuse  & Precoded signal & TOF & Profile & Simplex & SDMA & Simulation\\
\hline
\cite{wang2025bidirectional} & 2025 & Retro & DCO-OFDM & TOF & Distance & Half-duplex & - & Experiment\\
\hline
\cite{chen2025full} & 2025 & Retro & OFDM-PAM & TOF & Distance & Full-duplex & - & Experiment\\
\hline
\cite{du2025flexible} & 2025 & Retro & OFDM-MLS & TOF & Distance & Simplex & - & Experiment\\
\hline
\cite{chen2025experimental} & 2025 & Retro & DCO-OFDM & TOF & Distance & Full-duplex & OFDMA & Experiment\\
\hline
\cite{wang2025uav} & 2025 & Retro & DCO-OFDM & TOF & 3D position & Simplex & - & Simulation\\
\hline
\cite{zhang2026aquasac} & 2026 & Diffuse & FM-TC & FMCW & Distance/velocity & Simplex & - & Experiment\\
\hline
\cite{nikolaidou2026performance} & 2026 & Diffuse & DCO-OFDM & TOF & Distance & Simplex & - & Simulation\\
\hline
\cite{chen2026optical} & 2026 & Diffuse & RBPSK-FMCW & FMCW & Distance/velocity & Simplex & - & Experiment\\
\hline
\cite{li2026laco} & 2026 & Diffuse & LACO-OFDM & TOF & Distance & Simplex & - & Simulation\\
\hline
\cite{luong2026performance} & 2026 & Retro & OFDM-NOMA & TOF & Distance & Simplex & NOMA & Simulation\\
\hline
\cite{wen2026joint} & 2026 & Diffuse & ADO-OFDM & FMCW & Profile & Simplex & SDMA & Simulation\\
\hline
\cite{zhang2026waveform} & 2026 & Retro & NS-DCO-OFDM & TOF & Distance & Simplex & - & Simulation\\
\hline
\cite{wen2026achievable} & 2026 & Retro & PAM-FMCW & FMCW & Distance/velocity & Simplex & - & Simulation\\
\hline
\cite{ban2026centralised} & 2026 & Diffuse & OCDM-IM-FMCW & FMCW & Distance/velocity & Simplex & - & Experiment\\
\hline
\cite{xiong2026hybrid} & 2026 & Retro & DCO-OFDM & TOF & Distance & Full-duplex & SDMA & Experiment\\
\hline
\cite{du2026bidirectional} & 2026 & Retro & OFDM-MLS & TOF & Distance & Full-duplex & - & Experiment\\
\hline
\cite{wang2026multiuser} & 2026 & Retro & OFDM-MLS-CIM & TOF & Distance & Simplex & OFDMA/IMMA & Experiment\\
\hline
\cite{he2026bidirectional} & 2026 & Retro & DCO-OFDM & TOF & Distance & Full-duplex & - & Experiment\\
\hline
\cite{pang2026optical} & 2026 & Diffuse & AW-FMCW & FMCW & 2D position & Simplex & SDMA & Simulation\\
\hline
\end{tabular}
\label{tab:RO}
\end{table*}

Table~\ref{tab:RO} summarizes representative reflective OW-ISAC systems. Retroreflection and ToF-based ranging are common approaches, while developments in waveform integration, bidirectional transmission, and multiuser access extend the capabilities of these systems. The main lesson is that communication and sensing performance must be considered jointly across optical propagation, device characteristics, signal processing, and resource allocation.

Reflection channel modeling and optical configuration form the basis of system design. Sensing echoes undergo round-trip propagation, and the collected return power depends on source characteristics, target reflectivity, reflector aperture, incidence angle, and transmit-receive geometry. Channel models should therefore match the actual optical configuration. A CCR can improve return-light collection under suitable geometric conditions, but its operating range remains constrained by angular acceptance, blockage, and receiver geometry. Consequently, a reliable communication link does not necessarily ensure an adequate sensing return. Comparisons should specify the channel assumptions and optical configurations used.

Waveform design should balance data transmission, sensing performance, and device constraints. Communication-oriented, sequence-based, and hybrid waveforms offer different ways to share signal resources between the two functions. Their information mapping and power allocation affect both data recovery and echo processing. For IM/DD implementations, the emitted optical intensity must be real-valued and nonnegative and remain within the available optical power, bandwidth, and dynamic range. DC bias and clipping should be selected with both communication BER and sensing error in mind. Fair comparisons require comparable effective bandwidths, average and peak optical powers, and observation durations, so that waveform benefits can be distinguished from differences in allocated resources.

Sensing algorithms should be selected according to the receiver architecture and the desired outputs. ToF estimates propagation delay for ranging, while positioning requires additional geometric information or independent measurements. FMCW converts propagation delay into a beat frequency and can support joint range and velocity estimation with suitable waveform and receiver processing. Algorithm comparisons should account for calibration, synchronization, and processing overhead. Single-target estimation accuracy, the ability to resolve closely spaced targets, and the sensing update rate describe different capabilities and should be assessed separately.

Bidirectional transmission requires joint consideration of communication data recovery and sensing echo extraction. Successful DL and UL communication alone does not establish that the sensing receiver can adequately separate the reflected signal. Time-, frequency-, code-, wavelength-, and polarization-based separation introduce different requirements for guard intervals, bandwidth allocation, optical components, synchronization, and alignment. The choice of transmission mode should therefore account for resource utilization, transmit-receive isolation, and receiver dynamic range. Digital interference mitigation can improve signal separation when the front end preserves the required information, but it cannot generally recover information lost through saturation.

Multiple access requires coordination among user resource allocation, multi-target echo resolution, and user identification. For conventional CCRs illuminated by the same composite waveform, assigning communication resources to users does not automatically label their echoes. Data recovery, echo separation, and association with user identities should therefore be evaluated independently. Access schemes should reflect user distribution, link disparities, and sensing requirements. Strong returns may obscure weaker targets, making interference mitigation useful, although its effectiveness depends on the accuracy of channel and delay estimates. Spatial separation and target-side modulation provide further options for distinguishing users, with corresponding alignment and hardware requirements.

System evaluation should distinguish analytical predictions, simulation results, and experimental validation. Reported gains should be interpreted within the tested link distances, user counts, target motion, and processing conditions, including whether processing is online or offline. Communication BER and sensing error should be accompanied by effective data rate, sensing update rate, coverage, and implementation overhead. Practical feasibility ultimately requires both communication and sensing requirements to be met simultaneously under the same operating conditions.

\section{Other Emerging OW-ISAC Systems}

The directive and reflective architectures can be extended by exchanging information between communication and sensing, reconfiguring optical propagation, and incorporating energy delivery. These extensions introduce different forms of integration. Cooperative systems use communication or sensing outputs to assist the other function, RIS-assisted systems jointly control the optical paths supporting both functions, and power-transfer systems additionally allocate optical resources to energy harvesting. Since these mechanisms can coexist within a single architecture, the following discussion organizes them according to the additional information, propagation control, or energy function they introduce.

\subsection{Cooperative OW-ISAC Systems}

Cooperation in OW-ISAC is characterized by how information produced or conveyed by one function is used by the other. Communication can supply source identities and motion states for sensing, and sensing can provide channel observations, position estimates, or activity information for communication. The discussion distinguishes communication-aided sensing from sensing-aided communication, with iterative cooperation considered where the resulting communication adaptation also improves subsequent sensing.

\subsubsection{Communication-Aided Sensing}

Communication supports positioning by associating optical measurements with identifiable reference sources. An optical identification plugin inserts spreading codes into the information field of an existing VLC frame and recovers positioning information through code correlation. One implementation identifies the transmitting source, and another additionally conveys its coordinates and status~\cite{chen2017visible}. Embedding this information within the communication frame enables positioning metadata and payload data to share the transmission structure. The sensing contribution comes from establishing the correspondence between a received observation and its reference source, which is necessary before the observation can be used for localization.

For moving objects, communicated states can complement the information obtained from optical observations. A cooperative mobile robotics system integrates camera sensing with screen-camera communication, using the shared optical channel to observe robot motion and exchange velocity information for leader-follower formation control. Its processing methods account for image blur and display delay, and experiments demonstrate improved control performance over an extended Kalman filter benchmark~\cite{wang2023optical}. This extends communication assistance from source identification to the exchange of dynamic states. The distinction matters because motion information must be interpreted at the time represented by the corresponding image, making delay compensation part of the sensing and control mechanism.

\subsubsection{Sensing-Aided Communication}
Sensing can reduce channel acquisition overhead by supplying information from which the communication channel is reconstructed. In indoor OFDM VLC, location-based equalization uses receiver coordinates to estimate multipath channel parameters and compensate distortion~\cite{you2019performance}. Its MIMO extension reconstructs the channel matrix from PD coordinates, with the treatment of reflected paths becoming important when LOS-only modeling cannot adequately describe the received signal~\cite{zhang2023location}. Vehicular VLC obtains the required geometric information through retroreflection-based ranging and uses it to derive CSI for zero-forcing precoding~\cite{barrios2025positioning}. These methods depend on a sufficiently accurate mapping from geometry to the channel. For composite FSO channels, sensing assistance can instead supplement direct channel observations. Joint processing of communication pilots and sensing subcarriers supports Wiener-type CSI reconstruction, and the resulting posterior error variance adjusts the soft decisions used for data detection~\cite{kuang2026sensing}. The common objective is to improve channel knowledge, but the required side information differs between geometry-based prediction and observation-based reconstruction.

Sensed information also supports decisions about channel access and communication partners. Location-aware spectrum sensing uses position-dependent propagation information to detect spectrum occupancy in cognitive VLC, with likelihood-based, semi-blind, and nearly blind detectors accommodating different amounts of prior knowledge and noise uncertainty~\cite{jiang2021location}. In this case, positioning assists a communication access function, and spectrum occupancy is the quantity being detected. Relative positioning serves a different selection task in optical camera communication. Camera and LiDAR observations provide distance information for distance and color coding, enabling communication with selected targets and supporting bidirectional operation~\cite{utama2024enhancing}. In both cases, sensing supplies the variables needed for a selection decision, extending its role beyond channel estimation.

Once a link is selected, sensing can guide adaptation of its modulation parameters. Location-aware time-domain hybrid modulation adjusts the proportions of two modulation formats according to receiver movement, improving the use of channel conditions that vary across the coverage area~\cite{you2020location}. The OPTICS system uses received signal patterns to recognize human activity and adapts optical pulse widths to maintain communication under activity-induced disturbances~\cite{zhang2025optics}. The former translates geometric information into a transmission format, and the latter responds to environmental activity that affects signal reception. Their comparison shows that the useful sensing output depends on the adaptation task. Position is informative for predictable spatial channel variation, and activity recognition provides an additional input when disturbances arise from interactions with the environment.

Sensing-guided beam control further couples information acquisition with optical signal delivery. An LED-based system first combines broad communication coverage with device sensing, then uses the estimated locations for optical beamforming and TDMA-based directional service~\cite{zhang2025optical}. An iterative communication and positioning system repeatedly updates image-based position estimates and beam settings, demonstrating 3.62~cm positioning accuracy together with signal enhancement of 3 to 7~dB over a $100~\mathrm{cm}\times100~\mathrm{cm}$ region~\cite{ye2025deep}. The two-stage design uses sensing to establish a more favorable communication configuration, and the iterative design additionally feeds the improved optical observations back into positioning. This feedback explains how sensing-aided communication can develop into mutual assistance, provided that the beam updates remain consistent with terminal motion.

\subsubsection{Summary and Lessons Learned}

\begin{table*}[!t]
\centering
\caption{Representative Cooperative OW-ISAC Systems}
\renewcommand{\arraystretch}{1.5}
\begin{tabular}{cccccccc}
\hline
Reference & Year & Receiver & Waveform & Cooperative mechanism & Cooperative benefits \\ 
\hline
\cite{chen2017visible} & 2017 & PD & OOK & CDM-based ID transmission  & Optical identification of  transmitters \\
\hline
\cite{you2019performance} & 2019 & PD & DCO-OFDM & Location-based equalization & Multi-path effect mitigation \\
\hline
\cite{you2020location} & 2020 & PD & PAM & Location-aware adaptive modulation & Transmission capacity improvement \\
\hline
\cite{jiang2021location} & 2021 & PD & DCO-OFDM & Location-aware spectrum sensing & Sensing accuracy enhancement \\
\hline
\cite{zhang2023location} & 2023 & PD & MIMO-OOK & Location-based equalization & Spectral efficiency improvement \\
\hline
\cite{wang2023optical} & 2023 & Camera & Pixel matrix & SCC-based velocity information sharing & Leader-follower formation control \\
\hline
\cite{utama2024enhancing} & 2024 & Camera & DCC-OOK & Distance-aware signal modulation & Point-to-point/bidirectional communication \\
\hline
\cite{ye2025deep} & 2025 & Camera & OOK & Iterative beam adjusting/image recognition & Signal intensity/positioning accuracy enhancement \\
\hline
\cite{zhang2025optical} & 2025 & PD & DCO-OFDM & Location-based optical beamforming & Communication reliability/sensing accuracy enhancement \\
\hline
\cite{barrios2025positioning} & 2025 & PD & DCO-OFDM & Location-based channel estimation & CSI estimation accuracy enhancement \\
\hline
\cite{zhang2025optics} & 2025 & PD & VPPM & Human activity-aware signal modulation & LOS blockage effect mitigation \\
\hline
\cite{kuang2026sensing} & 2026 & PD & DCO-OFDM & Sensing-assisted reception & CSI estimation accuracy enhancement \\
\hline
\end{tabular}
\label{tab:Cooperation}
\end{table*}

Table~\ref{tab:Cooperation} summarizes representative cooperative OW-ISAC systems. The reviewed systems indicate that cooperation should be designed around the information needed by a specific downstream operation. Source identifiers and transmitted states support sensing through data association and motion information. Position and channel observations support communication through channel reconstruction, link selection, modulation, or beam control. Geometry-based methods are attractive when the propagation model is reliable, and direct observation fusion is useful when additional channel uncertainty must be retained in detection. For iterative beam adaptation, estimation accuracy must be considered together with update delay because both determine the next received observation. These distinctions provide a basis for selecting the sensing output and communication mechanism jointly.

\subsection{RIS-Aided OW-ISAC Systems}

RIS-assisted OW-ISAC extends joint design to the optical propagation and reception conditions. Its additional degrees of freedom depend on the surface architecture and deployment location, and their allocation depends on the communication and positioning requirements. The following discussion first distinguishes the available RIS architectures and then examines their configuration for joint communication and positioning.

\subsubsection{RIS Architectures}

Environment-side RISs introduce controllable reflected paths between optical transmitters and receivers. Mirror arrays redirect light through element orientations and assignments, providing additional paths when direct illumination is blocked or geometrically unfavorable. Reflecting architectures also include metasurface-based RISs and liquid crystal digital RISs. A comparative VLCP framework evaluates these three implementations through asymptotic capacity and positioning CRB, using weighted optimization to investigate their communication and positioning behavior~\cite{wu2026performance}. This common evaluation connects the physical implementation to joint performance and makes architecture selection part of the communication and positioning design. For OW-ISAC, the useful configuration must account for both the received signal level and the position-dependent observations produced by the selected paths.

Receiver-side RISs modify how light is collected at the terminal. A liquid crystal RIS receiver supports integrated visible light communication and localization, with transmit-power optimization used to improve sum rate or energy efficiency under positioning requirements~\cite{ahiaklo2025design}. Environment-side and receiver-side control can also be combined. A communication-centered VLCP system places tunable mirror arrays on smart walls and liquid crystal structures before the PDs, jointly optimizing mirror orientations, refractive indices, and transmit powers under positioning, illumination, and QoS constraints~\cite{wu2025communication}. The distinction between the two deployment locations is therefore functional. The wall controls the delivery of reflected light, and the receiver structure controls its subsequent reception. Their combined use allows these operations to be coordinated, but requires configuration variables from both parts of the optical link to be included in the system model.

\subsubsection{Joint Configuration and Resource Allocation}

The role assigned to positioning determines the objective of RIS configuration. A positioning-centered multi-LED system adjusts the RIS role according to LOS availability and jointly optimizes the surface parameters and power allocation to minimize the positioning CRLB~\cite{wu2025reconfigurable}. Communication-centered formulations instead maximize a communication metric subject to a prescribed positioning bound. This approach has been investigated for a single-LED system using a high-SNR asymptotic capacity model and for a reflecting RIS-assisted VLCP system operating at low SNR~\cite{wu2025design,wu2025design2}. The common constraint structure does not make the resulting configurations equivalent, since the capacity approximation, illumination geometry, and available measurements differ. These studies establish two distinct uses of RIS control, improving positioning as the primary objective or preserving a required positioning quality while allocating the remaining flexibility to communication.

With multiple users, surface configuration also determines how reflected optical resources are distributed. An O-RIS-assisted NOMA-VLC system optimizes element assignment through a modified iterative greedy algorithm to improve throughput and positioning performance~\cite{kahsay2025ris}. An integrated lighting, sensing, and communication system couples power allocation with slot and orientation-angle selection to minimize total transmit power~\cite{yang2026joint}. Element assignment governs which links benefit from the surface, and time allocation provides an additional means of sharing the available paths. Joint optimization is needed because changing an orientation or assignment changes the channel on which the power allocation is based. Greedy selection and alternating optimization provide tractable ways to handle such coupling, with their performance assessed relative to the particular objectives and constraints of each formulation.

For mobile users, configuration becomes a tracking process. A system combining an OIRS with a PD array uses sensing feedback to update beam alignment, allowing the surface to participate in maintaining the optical link~\cite{wang2024optical}. User speed, turbulence, and pointing errors affect the received observations and hence the alignment process. This introduces a dependency that is absent from a fixed-position optimization, since the selected surface setting must remain useful after estimation and control have been completed. The resulting design implication is to evaluate configuration quality over the tracking cycle, including the motion occurring between observations and surface updates.

\subsubsection{Summary and Lessons Learned}

\begin{table*}[!t]
\centering
\caption{Representative RIS-Aided OW-ISAC Systems}
\renewcommand{\arraystretch}{1.5}
\begin{tabular}{cccccccc}
\hline
Reference & Year & RIS type & RIS position & Number of RIS elements & Number of LEDs/PDs & Number of users \\ 
\hline
\cite{wang2024optical} & 2024 & MA & - & 1 & 1/4 & 1 \\
\hline
\cite{kahsay2025ris} & 2025 & MA & Wall & 150 & 1/1 & 3 \\
\hline
\cite{wu2025reconfigurable} & 2025 & MA & Wall & 400 & 4/1 & 1 \\
\hline
\cite{ahiaklo2025design} & 2025 & LC & Receiver & 1 & \{4, 9, 16\}/1 & 1$\sim$10 \\
\hline
\cite{wu2025communication} & 2025 & MA/LC & Wall/receiver & \{64, 256\}/1 & 4/1 & 3 \\
\hline
\cite{wu2025design} & 2025 & MA & Wall & 16$\sim$128 & 1/3 & 1 \\
\hline
\cite{wu2025design2} & 2025 & MA & Wall & 64 & 4/1 & 1 \\
\hline
\cite{yang2026joint} & 2026 & MA & Wall & 160 & 4/1 & 10$\sim$20 \\
\hline
\cite{wu2026performance} & 2026 & MA/LC/MS & Wall & 16/16/16 & 4/1 & 1 \\
\hline
\end{tabular}
\label{tab:RIS}
\end{table*}

Table~\ref{tab:RIS} summarizes representative RIS-aided OW-ISAC systems. RIS design involves both selecting where optical control is introduced and deciding how that control serves the system objective. Environment-side surfaces offer reflected-path control, and receiver-side structures provide a complementary means of adapting reception. Positioning-centered and communication-centered formulations then allocate these degrees of freedom according to different priorities. The reviewed studies consequently suggest selecting the architecture from the required path geometry and receiver configuration before optimizing powers, orientations, and element assignments. Multiuser operation further requires coordination across links, and mobility requires sufficiently timely configuration updates. Received-power enhancement alone is therefore an incomplete criterion for selecting a RIS-assisted OW-ISAC design.

\subsection{Power Transfer OW-ISAC Systems}

Power-transfer OW-ISAC incorporates energy harvesting into the joint use of optical signals for communication and sensing. Their design can be examined at three connected levels. The optical receiver establishes the information and energy conversion capabilities, signal splitting allocates the available resources, and waveform design adapts their temporal and amplitude structure to the required functions.

\subsubsection{Optical Receiver}

Receiver integration can use specialized devices for information detection and energy conversion or combine these functions within a photovoltaic (PV) device. A hybrid PD/PV system experimentally demonstrates communication reception, retroreflective ranging, and optical energy harvesting, allowing the communication and power-reception branches to use different devices~\cite{chu2026revolutionizing}. A silicon PV receiver provides a more integrated implementation by recovering communication signals and harvested energy from the same conversion device. Its communication response is frequency selective, which motivates joint optimization of subcarrier-group powers and the receiver splitting factor in a PV-based communication and positioning system~\cite{zhou2025resource}. The architectural choice thus changes the subsequent signal design. Specialized receivers provide separate information and energy reception capabilities, and shared PV reception requires communication resources to be matched to the device response.

Self-powered OPDs address the receiver energy requirement at the device level. A flexible near-infrared OPD operates at zero bias with a cutoff frequency of approximately 1.02~MHz at 1050~nm and supports optical communication together with photoplethysmographic monitoring~\cite{xia2025high}. This example broadens the available receiver technologies for low-power sensing and communication. Its energy contribution is the avoidance of an external detector bias, which must be distinguished from harvested electrical power delivered to a load. Accordingly, it complements the PV-based examples in Table~\ref{tab:PT} as a device-level approach to reducing energy requirements, without establishing the power budget of a complete self-sustained terminal.

\subsubsection{Signal Splitting}

Power splitting controls the allocation between information reception and energy harvesting, and must be coordinated with the transmitted signal resources. For OFDM-based communication and positioning, joint optimization of the receiver splitting factor and subcarrier powers has been used to minimize average BER under positioning and harvested-energy constraints~\cite{jin2024study}. A rate-oriented formulation optimizes the corresponding allocation to maximize throughput while satisfying positioning, energy, and LED power requirements~\cite{liang2024rate}. These designs share coupled allocation variables but emphasize different communication criteria. Their comparison shows why uniform subcarrier allocation and a fixed splitting factor can be inefficient, particularly when subcarriers experience unequal attenuation. The optimization must account for how the information signal remaining after splitting supports both decoding and positioning.

Time switching provides an additional allocation variable by controlling the durations assigned to different operating modes. Joint time and power allocation has been used to maximize harvested energy under communication-rate and positioning-error requirements~\cite{liang2023optimal}. In an FBMC-based system, joint time switching and power splitting instead maximize energy efficiency subject to energy-harvesting and positioning constraints~\cite{zhang2026energy}. A related formulation coordinates time and power in NLOS ultraviolet communication, positioning, and energy harvesting through successive convex approximation~\cite{zhang2026time}. The shared principle is to allocate resources across both operating duration and signal power. The different objectives remain significant, since maximizing collected energy, communication throughput, and energy efficiency need not select the same duration or splitting factor.

A further temporal dependency arises when harvested energy is used for subsequent communication. In a lightwave-powered underwater ISAC system, a shipborne access point supplies optical energy to underwater sensors, and the resulting operation combines uplink communication with target localization. The analysis links ship attitude, camera placement, and slot allocation to communication rate and sensing error~\cite{palitharathna2026lightwave}. Here, the collection interval affects the energy available for later transmission as well as the time left to use it. This mechanism should be distinguished from simultaneous power splitting, because the design must account for the order in which energy is collected and consumed. It extends resource allocation from sharing an incident signal to coordinating energy-supported communication and sensing over time.

\subsubsection{Waveform Design}

Waveform design determines how communication and sensing use the signal variations available around the mean optical level required for power delivery. A hybrid MLS-OFDM waveform concatenates sensing and communication sequences in time and jointly adjusts the amplitude allocation within the AC signal and between the AC and DC components~\cite{chu2026flexible}. The intra-AC allocation controls the relative resources assigned to communication and sensing, and the AC/DC allocation adjusts their relation to energy harvesting. Experimental validation shows how these controls provide tunable operating points under cutoff and saturation clipping. The two allocation variables therefore serve different purposes, but remain coupled through the finite transmitter dynamic range.

For a PV communication receiver, waveform design must additionally accommodate the different temporal resolutions needed for data recovery and ranging. MLS-PAM embeds a fast sensing sequence within a slower communication envelope so that communication can be recovered through the limited-bandwidth PV response, and the reflected signal retains the sequence used for sensing~\cite{chu2026flexible2}. This structure separates the temporal requirements of the two reception paths and allocates their amplitudes within a common dynamic range. In comparison, MLS-OFDM primarily provides flexible resource allocation between dedicated waveform components in a hybrid PD/PV implementation. The appropriate design consequently depends on which device recovers communication and which observation path resolves the sensing sequence. Temporal separation accommodates these different receiver capabilities without removing the bandwidth requirements of the sensing path.

\subsubsection{Summary and Lessons Learned}

\begin{table*}[!t]
\centering
\caption{Representative Power Transfer OW-ISAC Systems}
\renewcommand{\arraystretch}{1.5}
\begin{tabular}{ccccccccc}
\hline
Reference & Year & Receiver & Waveform & Splitting & Sensing channel & Sensing algorithm & Sensing output & Evaluation \\ 
\hline
\cite{liang2023optimal} & 2023 & PD & OOK & Time-Power & Directive & RSS & 2D position & Simulation \\
\hline
\cite{jin2024study} & 2024 & PD & DCO-OFDM & Power & Directive & RSS & 2D position & Simulation \\
\hline
\cite{liang2024rate} & 2024 & PD & DCO-OFDM & Power & Directive & RSS & 2D position & Simulation \\
\hline
\cite{zhou2025resource} & 2025 & PV & DCO-OFDM & Power & Directive & RSS & 2D position & Simulation \\
\hline
\cite{xia2025high} & 2025 & OPD & ASCII & - & Directive & PPG & HR/RR & Experiment \\
\hline
\cite{zhang2026time} & 2026 & PD & OOK & Time-Power & Diffuse reflective & RSS & 2D position & Simulation \\
\hline
\cite{zhang2026energy} & 2026 & PD & DCO-FBMC & Time-Power & Directive & RSS & 2D position & Simulation \\
\hline
\cite{palitharathna2026lightwave} & 2026 & PV & - & - & Diffuse reflective & Image processing & 2D position & Simulation \\
\hline
\cite{chu2026revolutionizing} & 2026 & PD/PV & DCO-OFDM & Power & Retro-reflective & TOF & Distance & Experiment \\
\hline
\cite{chu2026flexible2} & 2026 & PV & PAM-MLS & - & Retro-reflective & TOF & Distance & Simulation \\
\hline
\cite{chu2026flexible} & 2026 & PD/PV & OFDM-MLS & - & Retro-reflective & TOF & Distance & Experiment \\
\hline
\end{tabular}
\label{tab:PT}
\end{table*}

Table~\ref{tab:PT} summarizes representative power transfer OW-ISAC systems. The reviewed systems show that receiver selection precedes meaningful optimization of the communication, sensing, and energy tradeoff. A splitting ratio optimized for a specialized PD reception branch cannot be assumed suitable for a bandwidth-limited PV receiver, and an energy-harvesting interval has different implications when it must power subsequent transmission. Waveform design must then fit these choices within the available optical dynamic range. Evaluation should therefore report jointly attainable performance under a specified receiver architecture and resource configuration. For an energy-autonomous terminal, this assessment must also compare the usable harvested energy with the consumption of the intended operations, including the timing of energy availability.

\section{Challenges and Future Directions}

Recent advances have demonstrated the potential of OW-ISAC to jointly support information transmission and environmental perception. Building on these achievements, practical deployment requires reliable and adaptive operation in dynamic environments, where multiple devices must coordinate their communication and sensing functions under heterogeneous service requirements. The resulting dependencies introduce system-level challenges that extend beyond the performance optimization of individual links. This section discusses these challenges and the corresponding research opportunities from four perspectives, covering mobile, cooperative, intelligent, and secure OW-ISAC.

\subsection{Mobile OW-ISAC}

In mobile OW-ISAC, changes in terminal geometry affect both optical connectivity and the measurements on which sensing depends. Translation and rotation alter propagation distance, incidence angle, receiver field of view, and the visibility of transmitters and targets. Location-aware modulation, OIRS-assisted beam tracking, and iterative communication-positioning cooperation have provided initial ways to adapt optical links to these changes \cite{you2020location,wang2024optical,ye2025deep}. Their effectiveness nevertheless depends on obtaining and acting on sufficiently recent state information. Unlike a stationary link, a mobile system must preserve the sensing observations required for adaptation while the optical link carrying those observations is itself changing.

This dependence is particularly pronounced in highly directional operation. Narrow beams can concentrate received optical power, but they also reduce tolerance to pointing error and unexpected motion. Maintaining alignment requires frequent position or orientation updates, whereas a deteriorating link makes those updates harder to acquire or deliver. Camera exposure and acquisition, state estimation, feedback transmission, and beam actuation introduce delays between observing a terminal and adjusting the optical path. A higher measurement rate can limit state uncertainty but consumes time and processing resources; a lower rate reduces overhead at the risk of steering the beam toward an outdated position. The resulting uncertainty also complicates handover. An access point with a favorable communication channel may offer poor sensing geometry, and changing the serving node may interrupt the measurements needed to continue tracking. Although robust power allocation has accounted for the impact of positioning uncertainty on channel uncertainty \cite{ma2023robust}, the accumulation of such uncertainty through tracking loss, reassociation, and recovery remains insufficiently addressed.

A more complete mobility framework would couple motion prediction with measurement scheduling and uncertainty-aware optical control. Rather than maintaining a narrow beam until alignment fails, the system could use the predicted state and its uncertainty to determine when to acquire new measurements, enlarge the search region, or activate an alternative optical path. These decisions also require continuity across discovery, acquisition, tracking, handover, and recovery. IEEE 802.11bb specifies light communication PHY and MAC extensions \cite{ieee80211bb2023}, but transferring target identity, measurement timestamps, and estimation uncertainty between serving nodes remains an OW-ISAC-specific problem. An auxiliary communication link may preserve control signaling during optical blockage, although it cannot replace the lost optical observations. Consequently, evaluations of mobile OW-ISAC need to capture tracking interruptions, reacquisition time, handover-induced sensing loss, and control overhead in addition to data rate and positioning accuracy.

\subsection{Networked OW-ISAC}

In networked OW-ISAC, several optical access points may serve the same user, while each access point may also observe targets associated with other users. The choice of transmitting and receiving nodes therefore determines both the interference seen by each user and the geometry available for sensing. In a four-LED experiment, Liu et al. separated LED transmissions in time and eight user data streams by code, allowing receivers to recover data and distinguish the optical power received from individual LEDs for positioning \cite{liu2023dualdomain}. At the cell level, Yang et al. coordinated subcarrier and power allocation to maximize the sum rate subject to individual rate and positioning-accuracy requirements \cite{yang2020coordinated}. 

A further challenge arises when several nodes observe the same target. Zhang et al. studied distributed optical access points that first localize a device under broad illumination and then direct light toward its estimated position With several users, assigning a node to one device can also remove a useful viewing angle for another \cite{zhang2025optical}. For example, two cameras on the same side of a target may both receive strong reflections but have nearly parallel lines of sight. A third camera at a wider angle may contribute more to depth estimation even if it receives less optical power. Exploiting that view requires the network to associate the observations with the same target, align the camera coordinates, and account for differences in acquisition time. 

Future work could select serving and sensing nodes jointly, using each additional observation’s expected reduction in position uncertainty and the cost of sharing it. A node could send a timestamped bearing and its uncertainty during routine tracking, then forward an image when two nearby targets are difficult to distinguish. Evaluation should vary user density and the number of participating nodes independently. Reporting the fraction of users that meet both a minimum data rate and a positioning-error requirement, together with the traffic exchanged between nodes, would reveal when additional cooperation improves service.

\subsection{Underwater and Air–Water OW-ISAC}

In underwater OW-ISAC, the water itself affects both the data link and the measurements used for sensing. In a 50-m pool experiment, an angular-diversity receiver recovered data and estimated the transmitter direction from the relative strengths of the received optical pulses~\cite{zhang2024real}. AquaSaC demonstrated underwater data transmission and estimation of distance and velocity using a single optical waveform~\cite{zhang2026aquasac}. Absorption reduces the received optical power, while scattering can alter both the amplitude and the phase of the received modulation~\cite{cochenour2017underwater}. A decrease in received power can therefore arise from a longer propagation path, a change in water clarity, or a pointing error. A ranging or alignment algorithm that relies on received power alone may confuse these effects.

A link crossing the air--water interface faces an additional geometric uncertainty. A change in the local surface slope alters the direction of the refracted ray, so the received spot can move even when both terminals are stationary. For the air-to-water direction, Zhao et al. numerically evaluated an aerial LED system that combines OFDMA transmission with particle-filter positioning of submerged users~\cite{zhao2023integrated}. In the reverse direction, Di et al. experimentally demonstrated that image-based tracking can mitigate beam misalignment caused by surface waves and receiver motion~\cite{di2024waterair}. Correcting the spot displacement can restore communication, but estimating the terminal position also requires determining how much of that displacement arose at the surface.

One research direction is to combine optical observations with time-aligned measurements of platform orientation and local surface slope. The resulting uncertainty estimate could guide the choice between widening the beam to maintain data delivery and acquiring an additional angular observation to refine the position estimate. Experiments should vary water clarity, wave conditions, and platform motion independently before combining them in field trials. Alongside data rate and positioning error, the fraction of time during which both requirements are met would indicate how often the system can deliver data and a reliable position estimate simultaneously. 

\subsection{Intelligent OW-ISAC}

Analytical channel and device models provide essential structure for OW-ISAC design, but their parameters may be difficult to maintain as environments, terminals, and service demands change. This motivates learning-based methods for parts of the estimation and control process that are difficult to specify accurately in advance. Reinforcement learning has been investigated for resource allocation in integrated VLCP \cite{yang2019reinforcement}, while activity-aware optical sensing has been used to adapt communication signals to human-induced channel changes \cite{zhang2025optics}. The central difficulty is not whether a learned policy can improve performance under its training conditions, but whether it remains dependable after the physical conditions governing its observations have changed.

Two effects make this question especially important in OW-ISAC. First, measurements depend jointly on transmitter radiation, surface reflection, ambient illumination, receiver orientation, and device response. A model trained in one room or with one receiver may therefore exploit correlations that do not persist elsewhere, while collecting synchronized communication, sensing, and ground-truth data over all relevant conditions is expensive. Second, the controller affects the data on which it will later rely. Beam steering changes the illuminated region, exposure control changes image measurements, and resource allocation determines which channel states and targets are observed. An inaccurate decision can consequently degrade the quality of subsequent observations and reinforce its own error. Online exploration further consumes optical resources and may violate instantaneous communication, sensing, or power constraints. For self-powered devices, adaptation must also account for computation and signaling energy, in addition to the harvested-energy requirements considered in existing resource-allocation studies \cite{zhang2026energy}.

These limitations favor physically informed learning over unrestricted replacement of model-based control. Optical geometry and measured device characteristics can constrain the learned representation, while nonnegative optical intensity, transmitter dynamic range, and service requirements define the set of admissible actions. Data-driven adaptation can then address residual uncertainty within those limits. Robust operation additionally calls for uncertainty-aware decisions and a conventional tracking or allocation fallback when the learned model is operating outside its validated conditions. Transfer across devices and deployment environments offers a way to reduce repeated calibration, but requires evaluation under deliberately changed geometry, illumination, motion, and blockage rather than only randomly divided training data. Distributed learning brings a separate tradeoff between model sharing and local adaptation because synchronization, privacy protection, and stale updates also consume network resources. Reproducible datasets and testbeds will be most informative when they report not only prediction accuracy but also constraint violations, adaptation latency, computational energy, and end-to-end communication and sensing performance.

\subsection{Secure OW-ISAC}

OW-ISAC introduces a security dependency beyond the protection of communication payloads. Sensing results may determine where an optical beam is directed, which user is served, or how a channel-dependent transmission strategy is configured. Consequently, an inaccurate or manipulated observation can affect subsequent communication and sensing operations even when the data transport itself is protected. Location-dependent physical-layer protection has been explored in integrated VLC \cite{fang2023integrated}, illustrating both the value of sensing information for secure transmission and the reliance of such protection on trustworthy position or channel estimates. Position and activity measurements also create privacy risks because they may reveal user behavior independently of the information carried by the communication link.

The threat surface is shaped by the actual optical paths and by who can illuminate or observe the receiver. Directionality may restrict unintended reception, but it does not ensure confidentiality when an adversary has access to the transmitted beam or a suitable reflection. Optical interference and forged signals can threaten service availability or measurement integrity, while a compromised cooperating node may inject false observations or control requests into a fusion process. The consequences can extend beyond a single corrupted estimate. Manipulated position or activity information may alter beam steering, user association, or resource allocation and thereby change which observations are acquired next. Moreover, the authenticity of a reporting terminal does not establish the physical origin of a reflected optical measurement, just as encryption of a sensing report does not verify the measurement from which it was produced. These distinctions separate communication confidentiality, measurement integrity, control authorization, service availability, and the privacy of legitimate sensing operations.

Protection mechanisms need to follow these separate trust boundaries. Authentication and integrity protection can secure the exchange of measurements and control commands, while validation of the underlying optical observations may require geometric consistency checks, corroboration from independent receivers, or unpredictable probing where supported by the hardware. EDHOC, specified in RFC 9528, offers a lightweight authenticated key-exchange mechanism for constrained devices and could support the establishment of protected control channels \cite{rfc9528edhoc}; it does not by itself establish the provenance of sensed objects or authorize the subsequent use of their information. An OW-ISAC security framework must also specify which entities may initiate sensing, how results may be shared, and when they should be discarded. Evaluating such mechanisms requires joint consideration of attack detection, false alarms, recovery delay, and their impact on communication continuity and sensing quality. A protection scheme that imposes excessive optical overhead or interrupts tracking may undermine the very service it is intended to secure.

Across these directions, practical OW-ISAC depends on preserving the validity of information as it moves between optical measurements, network exchange, and control decisions. Mobility places a limit on how long an estimate remains useful, cooperation determines whether observations can be combined at an acceptable cost, intelligence governs adaptation under imperfect models, and security determines which information can be trusted and used. Progress toward deployable systems will therefore require experiments that assess these interactions, rather than treating communication throughput and sensing accuracy as isolated outcomes.

\section{Conclusions}

This survey has systematically reviewed OW-ISAC by connecting system architectures with the physical mechanisms, signal processing methods and resource allocation strategies supporting communication and sensing. Directive and reflective systems were distinguished according to the optical propagation paths used to obtain sensing information, providing a common basis for examining their channel models, waveform designs and sensing algorithms. Communication–sensing multiplexing, bidirectional transmission, and multiple access were further examined to clarify their respective roles in resource sharing, signal separation and multiuser operation.
The reviewed studies highlight that communication and sensing performance depend jointly on propagation conditions, optical device characteristics, waveform properties and receiver configurations. Therefore, waveform and algorithm benefits need to be interpreted alongside bandwidth, optical power, synchronization, calibration and receiver dynamic range. In reflective multiuser systems, separating communication signals from different users, resolving echoes from multiple targets and associating echoes with users are distinct tasks that require separate evaluation. Similarly, sensing accuracy, resolution and update rate characterize different aspects of sensing performance and should be evaluated together when comparing system designs. Cooperative OW-ISAC, RIS-aided OW-ISAC, and  power transfer OW-ISAC systems extend these capabilities through information exchange, optical path control and energy harvesting. Their effectiveness depends on the associated coordination overhead, device constraints, and interactions among communication, sensing and power delivery. Moving toward practical deployment requires maintaining useful sensing observations and reliable communication during mobility, coordinating measurements across nodes, supporting dependable learning-assisted adaptation and protecting sensing information and control operations. Future research should combine these considerations with experimental evaluation under realistic operating conditions, jointly assessing communication continuity, sensing quality, processing latency and energy consumption.

\bibliographystyle{IEEEtran}
\bibliography{mylib}

\end{document}